%% file: main.tex
\documentclass[a4paper,11pt]{article}
\usepackage[T1]{fontenc}
\usepackage[utf8]{inputenc}
\usepackage[a4paper,textwidth=160mm,top=25mm,bottom=24mm,
  headheight=14pt,headsep=7mm,footskip=12mm]{geometry}
\usepackage{amsmath}
\usepackage{newtxtext,newtxmath}
\usepackage{microtype}
\usepackage{graphicx}
\usepackage{array,booktabs,tabularx,makecell}
\usepackage{xcolor}
\usepackage{titlesec,fancyhdr}
\usepackage{caption}
\usepackage[authoryear,round]{natbib}
\usepackage{xurl}
\usepackage{hyperref}
\usepackage{bookmark}
\usepackage{needspace}
\usepackage{placeins}

\definecolor{ink}{HTML}{142D40}
\definecolor{water}{HTML}{126376}
\definecolor{slate}{HTML}{475E6D}
\definecolor{rulegray}{HTML}{A7BAC4}
\hypersetup{
  pdftitle={SWMM-ACE: An Agent-Centric Modelling Environment for Urban Drainage Systems},
  pdfauthor={Yue Zheng, Weitian Chen, Chengna Xu, Run Lin, Shengnan Fu, Yiping Zhang, Yongchao Zhou, Tuqiao Zhang},
  pdfsubject={Urban drainage modelling with SWMM and large language model agents},
  pdfkeywords={Urban drainage modelling, SWMM, Large language model, Agent-computer interface, Parameter calibration, Design optimisation},
  pdflang=en-GB,colorlinks=true,linkcolor=water,citecolor=water,urlcolor=water,
  bookmarksnumbered=true,bookmarksopen=true,bookmarksopenlevel=1
}
\newcommand{\doi}[1]{\href{https://doi.org/#1}{\nolinkurl{doi:#1}}}

\fancypagestyle{firstpage}{\fancyhf{}%
  \fancyfoot[C]{\normalfont\small\color{slate}\thepage}}
\titleformat{\section}{\color{ink}\bfseries\fontsize{15}{18}\selectfont}
  {\thesection.}{.5em}{}
\titleformat{\subsection}{\color{ink}\bfseries\fontsize{12.5}{15.2}\selectfont}
  {\thesubsection}{.6em}{}
\titleformat{\subsubsection}{\color{ink}\bfseries\normalsize}
  {\thesubsubsection}{.55em}{}
\titlespacing*{\section}{0pt}{14pt plus 3pt minus 2pt}{6pt}
\titlespacing*{\subsection}{0pt}{11pt plus 2pt minus 2pt}{4pt}
\titlespacing*{\subsubsection}{0pt}{9pt plus 2pt minus 1pt}{3pt}
\newcommand{\tabnote}[1]{\par\vspace{3pt}{\fontsize{9.2pt}{11.2pt}\selectfont
  \noindent #1\par}}
\graphicspath{{figures/}}

\newcommand{\paperline}{\par\noindent{\color{rulegray}\rule{\linewidth}{.45pt}}\par}

\begin{document}
\input{sections/frontmatter}
\input{sections/introduction}
\input{sections/methodology}
\input{sections/case-study}
\input{sections/results}
\input{sections/conclusions}
\input{sections/declarations}

\clearpage
\phantomsection
\addcontentsline{toc}{section}{References}
\markboth{References}{}
\bibliographystyle{abbrvnat}
\bibliography{references}

\clearpage
\input{sections/supplement}
\end{document}

%% file: sections/frontmatter.tex
\newcommand{\papertitle}{SWMM-ACE: An Agent-Centric Modelling\\
  Environment for Urban Drainage Systems}
\newcommand{\paperauthors}{%
  Yue Zheng\textsuperscript{a,b}, Weitian Chen\textsuperscript{b},
  Chengna Xu\textsuperscript{c}, Run Lin\textsuperscript{d},\\[1.5pt]
  Shengnan Fu\textsuperscript{b}, Yiping Zhang\textsuperscript{a,b},
  Yongchao Zhou\textsuperscript{a,b,*}, Tuqiao Zhang\textsuperscript{a,b}}
\newcommand{\paperaddresses}{%
  \textsuperscript{a}\,The Institute of Municipal Engineering, Zhejiang University, Hangzhou, China.\\
  \textsuperscript{b}\,Innovation Center of Yangtze River Delta, Zhejiang University, Jiaxing, China.\\
  \textsuperscript{c}\,Ningbo Water \& Environment Group, Ningbo, China.\\
  \textsuperscript{d}\,The Department of Engineering, Faculty of Environment, Science and Economy, University of Exeter, Exeter, U.K.\\[3pt]
  \textsuperscript{*}\,Correspondence to: \href{mailto:zhoutang@zju.edu.cn}{zhoutang@zju.edu.cn} (Yongchao Zhou)}
\title{\papertitle}
\author{\paperauthors}
\date{}

\thispagestyle{firstpage}
\pdfbookmark[1]{Abstract}{abstract}
\begingroup
  \centering
  {\fontsize{22.5pt}{25.5pt}\selectfont\bfseries\color{ink}\papertitle\par}
  \vspace{11pt}
  {\fontsize{12pt}{14pt}\selectfont\paperauthors\par}
  \vspace{7pt}
  {\fontsize{9.5pt}{11.8pt}\selectfont\color{slate}\paperaddresses\par}
\endgroup
\vspace{3pt}
\paperline
\vspace{6pt}
\begingroup
  \setlength{\parindent}{0pt}
  {\bfseries\large\color{ink}Abstract\par}
  \vspace{3pt}
  \fontsize{10.5pt}{13.2pt}\selectfont
  Urban drainage modelling software has traditionally been designed for human-computer interaction.
Engineers determine which model inputs to adjust together and which checks to repeat after each revision.
As large language model (LLM) agents undertake modelling tasks, it remains unclear how the division of these responsibilities between the agent and the software affects the reliability of task completion.
This study proposes an Agent-Centric Environment for the Storm Water Management Model (SWMM-ACE).
An agent specifies the intended changes to runoff parameters or drainage facilities through an agent-computer interface.
The four layers of the interface translate these decisions into consistent model inputs, analyse the simulated response, compare alternative model versions and verify the version selected for submission.
We evaluated four workflows across six tasks and 11 LLM configurations on the Astlingen drainage network.
With the same search algorithms, SWMM-ACE and a workflow with predefined tools achieved 13 and 14 successful calibrations in 22 runs, respectively.
In design optimisation, SWMM-ACE met the hydraulic targets less often than the workflow with predefined tools (30 versus 33 of 44 runs).
Of the designs meeting these targets, 23 of 30 (76.7\%) with SWMM-ACE and three of 33 (9.1\%) with predefined tools were submitted and passed independent evaluation.
These findings suggest that incorporating engineering relationships and checks into the agent-computer interface is particularly useful when a single model revision affects several interdependent constraints.\par
  \vspace{6pt}
  \small\textbf{\color{ink}Keywords:} Urban drainage modelling, SWMM, Large language model, Agent-computer interface, Parameter calibration, Design optimisation\par
\endgroup
\paperline

%% file: sections/introduction.tex
\section{Introduction}\label{sec:1}

Urban drainage modelling relies on close interaction between engineers and simulation software.
In the Storm Water Management Model (SWMM), runoff generated over individual subcatchments is routed through a network of conduits, junctions and storage facilities \citep{Niazi2017Storm}.
The flow at a given location depends on the spatial distribution of runoff and the conveyance and storage available upstream \citep{NgamalieuNengoue2019Urban,Wang2017Optimization}.
To investigate a high water level at a junction, for example, an engineer can trace the contributing area on the network map, compare inflow hydrographs and examine the downstream water surface profile \citep{Rossman2022Storm}.
In this form of human-computer interaction (HCI), the software assists with the analysis while the engineer selects the next action \citep{Parasuraman2000model}.
The engineer combines these observations to decide which inputs to revise together and which checks to repeat after each revision.

With a programming interface, a modeller can write a script to modify SWMM inputs, run the model and extract simulated flows at selected locations \citep{McDonnell2020PySWMM,Pichler2025swmm}.
Once the performance indicators have been specified, the same analysis can be repeated for a series of rainfall events \citep{Shinma2014Incorporating}.
In practice, the results may also influence the choice of locations.
For instance, an unexpected peak in a hydrograph may prompt an examination of flows at successive upstream junctions.
An agent based on a large language model (LLM) can interpret a modelling request in natural language \citep{Yan2026AI} and use the results of one operation to select the next \citep{Yao2023ReAct}.
In urban drainage applications, this capability has been used to retrieve information on network components, simulate alternative scenarios and interpret the results in relation to local conditions \citep{Dong2026Resource,Tobias2026Agent,Wang2026Automating}.

In moving from HCI to an agent-computer interface (ACI), a central question is how much of the engineering procedure to incorporate into each operation available to the agent \citep{Yang2024SWE}.
In hydrological forecasting, agents completed more tasks when domain experts specified the sequence of modelling operations \citep{Li2026Grounding}.
In SWMM, this question also arises within a single operation, such as the extraction of a peak flow.
An engineer reading a hydrograph can check the reporting interval in the simulation settings.
An agent requesting the maximum flow may receive a value without the corresponding reporting interval.
A peak between two reporting times may then go undetected.
The agent could retrieve the flows at every routing step, or the software could return the peak over these steps and its time of occurrence.

The same issue arises when a model is revised.
A single decision may require changes to several related inputs, and a revision made to satisfy one requirement can alter a flow or water level that previously met its target.
Recording the simulation conditions and outputs with each set of inputs allows the results of a revision to be reproduced \citep{Hutton2016Most,Knoben2022Community,Zhang2026Agentic}.
In water systems modelling, LLM workflows yielding similar simulation accuracy or objective values can differ in their completion rates and computational costs \citep{Teuber2026Call,Wang2027Where,Wang2026Towards}.
Once the simulation targets have been met, it remains unclear whether assigning related input adjustments and engineering checks to the software helps the agent submit a model that passes independent evaluation.

To investigate this question, we developed an Agent-Centric Environment for SWMM (SWMM-ACE).
A single LLM agent specifies the intended change in engineering terms.
SWMM-ACE translates the request into a set of related input changes and records the simulation results and checks for that version.
We compared four workflows on the Astlingen drainage network, focusing on SWMM-ACE and a workflow that provided the same numerical search algorithms through predefined tools.
Parameter calibration and design optimisation served as contrasting test cases.
In the former, runoff parameters are assessed under different rainfall patterns with the network geometry held fixed \citep{Broekhuizen2020Event}.
In the latter, one modification may affect several hydraulic, geometric and cost constraints \citep{Anwer2024Hydraulic,Shao2017novel}.
For each workflow, we examined how often models that met the simulation targets also satisfied the engineering requirements and were submitted by the agent.

%% file: sections/methodology.tex
\section{Methodology}\label{sec:2}

In SWMM-ACE, the agent can request a change in a physical property of a drainage facility without specifying each entry in the SWMM input file.
The environment determines which entries must change together and which checks apply to the revised model.
The resulting feedback allows the agent to compare alternatives and decide whether to revise or submit the model.

\subsection{Architecture of SWMM-ACE}\label{sec:2.1}

\begin{figure}[!htbp]
  \centering
  \includegraphics[width=\linewidth]{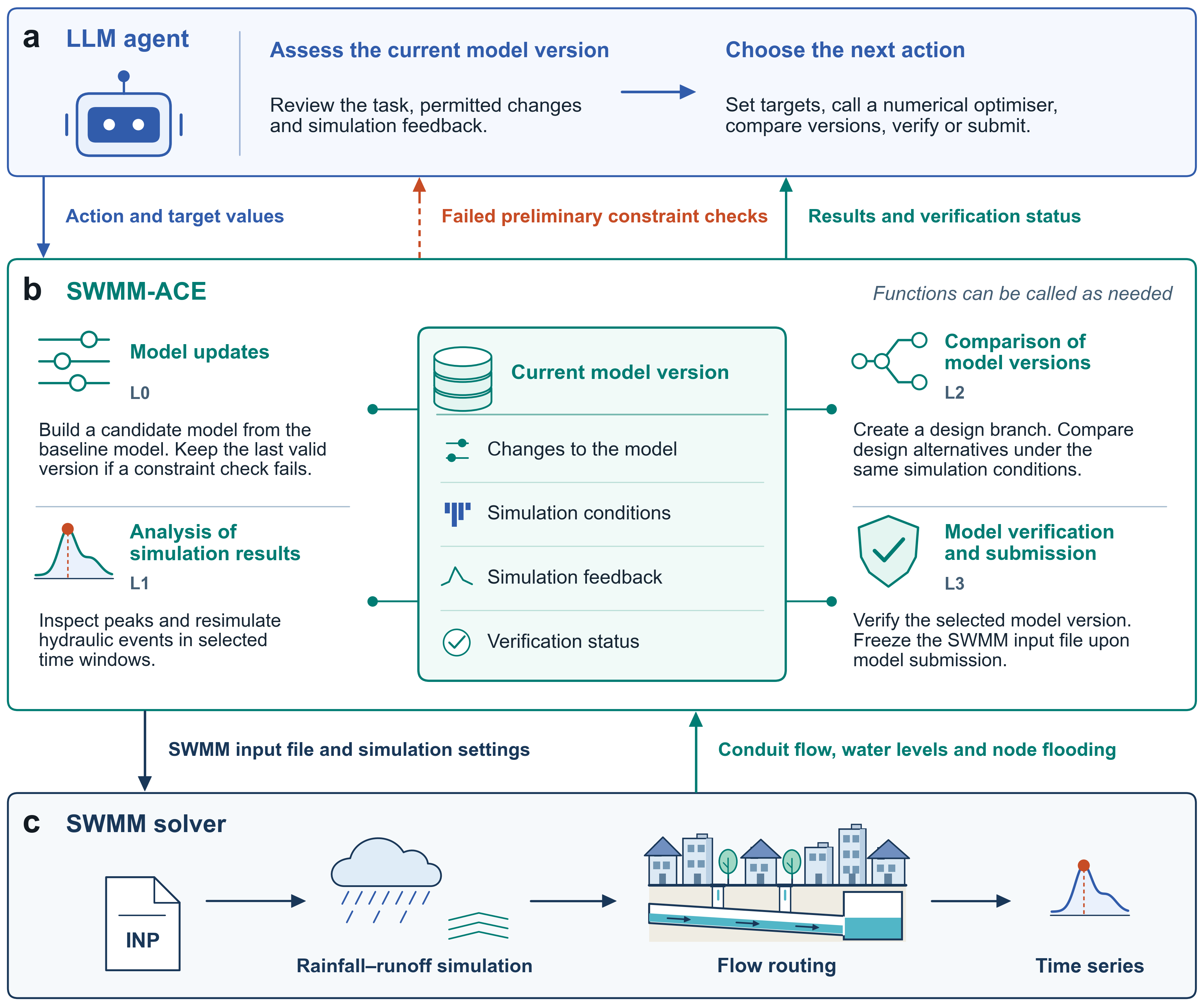}
  \caption{\textbf{Architecture of SWMM-ACE.} \textbf{(a)} Selection of a modelling operation by the LLM agent. \textbf{(b)} Four layers of the interaction environment and the information associated with the current model version. The dashed arrow indicates feedback following a failed preliminary check. \textbf{(c)} Rainfall-runoff simulation and flow routing in SWMM.}
  \label{fig:1}
\end{figure}

Fig.~\ref{fig:1} shows how the LLM agent, SWMM-ACE and the SWMM solver interact.
The initial inputs comprise a baseline SWMM model, a modelling objective, a set of permitted modifications and criteria for assessing the final model.
At each interaction turn, the agent selects an operation and specifies its arguments (Fig.~\ref{fig:1}a).
The agent may inspect or revise the model, examine a previous simulation, compare alternatives, request verification or submit a model.

SWMM-ACE separates agent orchestration from hydrological and hydraulic modelling.
A Python interaction loop passes each request from the LLM agent to the appropriate layer of the environment (Fig.~\ref{fig:1}b).
When a simulation is required, SWMM-ACE supplies the input file and simulation settings to the SWMM solver, which computes surface runoff and routes the resulting flows through the network~(Fig.~\ref{fig:1}c).
The environment extracts the quantities relevant to the request and returns them to the agent.
The engineering procedures are independent of the framework used to coordinate the agent's actions.

\subsection{Four interaction layers and their engineering semantics}\label{sec:2.2}

The meaning of a modelling request depends on the component, the physical quantity and the conditions under which it is evaluated.
The four layers share this information through the selected model version.
The agent can, for instance, compare two versions, examine a hydraulic event in either simulation and decide which version to revise.

\subsubsection{Model updates (L0)}\label{sec:2.2.1}

A model update specifies the component, the property and its target value.
SWMM-ACE builds a candidate input file from the baseline model and the latest target for each property.
A revised target replaces the previous value.
For a quantity expressed as an addition, the target always refers to the total increase relative to the baseline.

At a junction, for example, the sum of the invert elevation and the maximum depth gives the ground elevation.
If the invert is lowered, SWMM-ACE increases the maximum depth by the same amount to preserve the ground elevation.
It adjusts the downstream offsets of incoming conduits to maintain the required pipe end elevations.
The upstream end of an outgoing conduit may move with the junction, in which case SWMM-ACE reports the change in slope and checks the revised geometry.
If a preliminary check fails, the environment identifies the affected component and retains the preceding valid version.

\subsubsection{Analysis of simulation results (L1)}\label{sec:2.2.2}

SWMM-ACE relates each simulated quantity to its location, time and method of extraction.
Where reference hydrographs are available, the agent receives measures of agreement in flow and volume at individual locations and across the network.
For a hydraulic event, the agent can examine both the SWMM report and the response at individual routing steps.
For example, the report gives the overflow volume at a node, while the routing steps allow the onset and peak rate of overflow to be identified even when the event falls between two reporting times.

For a closer examination of an event, the agent can specify a time window and the nodes or conduits of interest.
SWMM-ACE reruns the corresponding model under the original simulation conditions and extracts the response within that window.
The timing of an upstream discharge can then be related to a downstream rise in water level.

\subsubsection{Comparison of model versions (L2)}\label{sec:2.2.3}

To compare two alternatives, the agent can create two branches from a common model version.
Revising one alternative creates a new version linked to its parent and leaves the other branch unchanged.
Under the same simulation conditions, SWMM-ACE relates differences in the modifications and their costs to changes in overflow volume, peak rate and time of overflow onset at individual nodes.

When the agent requests a combination of two alternatives, SWMM-ACE checks for conflicting targets and dependencies among the components modified since their last common version.
Compatible changes are combined in a new input file and simulated together to determine their joint hydraulic effect.

\subsubsection{Model verification and submission (L3)}\label{sec:2.2.4}

SWMM-ACE checks the selected version for changes to protected inputs, continuity errors in runoff and flow routing, and compliance with the performance criteria available during interaction.
Where required, verification also covers geometry, cost, sensitivity to the routing time step and performance under additional scenarios.
Each check is recorded with the input file, simulation conditions and criteria used in the assessment.
The record applies only to the version examined, even if the branch retains its name after a revision.

The agent can request verification at any stage and use the results to revise the model.
At submission, SWMM-ACE repeats the required checks on the current version of the selected branch.
If any check fails, the environment identifies the unmet requirement and returns control to the agent.
Otherwise, it retains the verified input file as the submitted model.

\subsection{Allocation of modelling responsibilities across workflows}\label{sec:2.3}

We compared SWMM-ACE with three workflows that differ in the guidance and operations available to the agent (Table~\ref{tab:1}).
Following previous work on SWMM automation, we distinguished written procedures from predefined tools.
In the Bare-model and Skill-based workflows, the agent writes the scripts for model modification and analysis.
The Skill-based workflow also supplies instructions for performing and checking these operations.

The Tool-based workflow and SWMM-ACE provide the same numerical search algorithms but differ in how they implement and check a proposed change.
The predefined tools act on the current input file, which the agent can submit directly.
SWMM-ACE interprets the change relative to the baseline and the other modifications on the selected branch, retains alternative versions for comparison and verifies the selected version at submission.

\begin{table}[!htbp]
  \caption{Model modification, simulation and submission in the four workflows.}
  \label{tab:1}
  \input{tables/tab1}
\end{table}

\subsection{Independent evaluation of the final model}\label{sec:2.4}

At the end of each run, the submitted SWMM input file is archived.
If the agent has not submitted a model, the last candidate file is retained.
An independent evaluation program reruns the archived model and applies the same criteria to all workflows for a given task.
This evaluation includes any conditions withheld from the agent during interaction.

The final models are grouped according to whether they meet the simulation targets under the reference conditions and whether they also pass all the engineering checks.
Among models meeting both requirements, only those submitted by the agent count towards task success.

\Needspace{11\baselineskip}
The task success rate (TSR) and the number of tokens per successful run are calculated as:
\input{equations/eq1}
\input{equations/eq2}
where \(N\) is the number of assigned runs, \(S\) is the number of successful runs, and \(I_i\) and \(O_i\) are the numbers of input and output tokens in run \(i\), respectively.
All assigned runs contribute to the totals, including runs with invalid inputs and those without submission.
The number of tokens per successful run is undefined when \(S\) is zero.

\subsection{Implementation of the agent-software interaction}\label{sec:2.5}

The system message specified the available operations and the response format.
The task message described the modelling objective, the evaluation criteria and the limit on interaction turns.
At each turn, the Python program sent the conversation history to the LLM through a chat completion API. The agent returned a Python code block in the two script-based workflows or an operation and its arguments in JSON format in the Tool-based workflow and SWMM-ACE. The program executed the request and appended the results or the error message to the conversation.
Interaction continued until submission or until the turn limit was reached.

SWMM input files were read and modified using swmm-api.
PySWMM \citep{McDonnell2020PySWMM} and the SWMM Toolkit provided access to hydraulic variables at individual routing steps.
For each model version, SWMM-ACE recorded a SHA-256 checksum of the input file.
The version identifier distinguished successive revisions, whereas the checksum allowed the files used for simulation, verification and submission to be compared directly.
A call to a numerical optimiser counted as one interaction turn.
The number of candidate evaluations within each call was recorded separately.

%% file: tables/tab1.tex
\begingroup%
\fontsize{9.5}{11.4}\selectfont%
\setlength{\tabcolsep}{4.5pt}%
\renewcommand{\arraystretch}{1.06}%
\begin{tabularx}{\linewidth}{@{}l>{\raggedright\arraybackslash}p{.25\linewidth}>{\raggedright\arraybackslash}X>{\raggedright\arraybackslash}X@{}}
\toprule
\textbf{Workflow}
  & \textbf{Model modification}
  & \textbf{Simulation and feedback}
  & \textbf{Comparison and submission} \\
\midrule
Bare-model
  & Python scripts written by the~agent
  & The agent runs SWMM and extracts results using scripts.
  & The agent compares outputs and submits the file via a script. \\
\addlinespace[3.5pt]
Tool-based
  & Predefined functions applied to the current input file
  & Separate functions run SWMM, analyse results and call the~optimiser.
  & The agent compares results and can submit the current file directly. \\
\addlinespace[3.5pt]
Skill-based
  & Python scripts guided by written procedures and design~criteria
  & The agent implements the prescribed analysis and checks in~scripts.
  & The agent evaluates alternatives and submits the file via a script. \\
\addlinespace[3.5pt]
SWMM-ACE
  & Model updates from the baseline with preliminary constraint checks
  & Updates return simulation results. Event analysis and numerical optimisation are available.
  & The agent compares model versions and submits a verified~version. \\
\bottomrule
\end{tabularx}%
\endgroup%

%% file: equations/eq1.tex
\begin{equation}
  \mathrm{TSR} = \frac{S}{N} \times 100\%
  \label{eq:1}
\end{equation}

%% file: equations/eq2.tex
\begin{equation}
  \text{Tokens per successful run}
  = \frac{\displaystyle\sum_{i=1}^{N} (I_i + O_i)}{S}
  \label{eq:2}
\end{equation}

%% file: sections/case-study.tex
\section{Case study}\label{sec:3}

\subsection{The Astlingen drainage network}\label{sec:3.1}

\begin{figure}[!htbp]
  \centering
  \includegraphics[width=\linewidth]{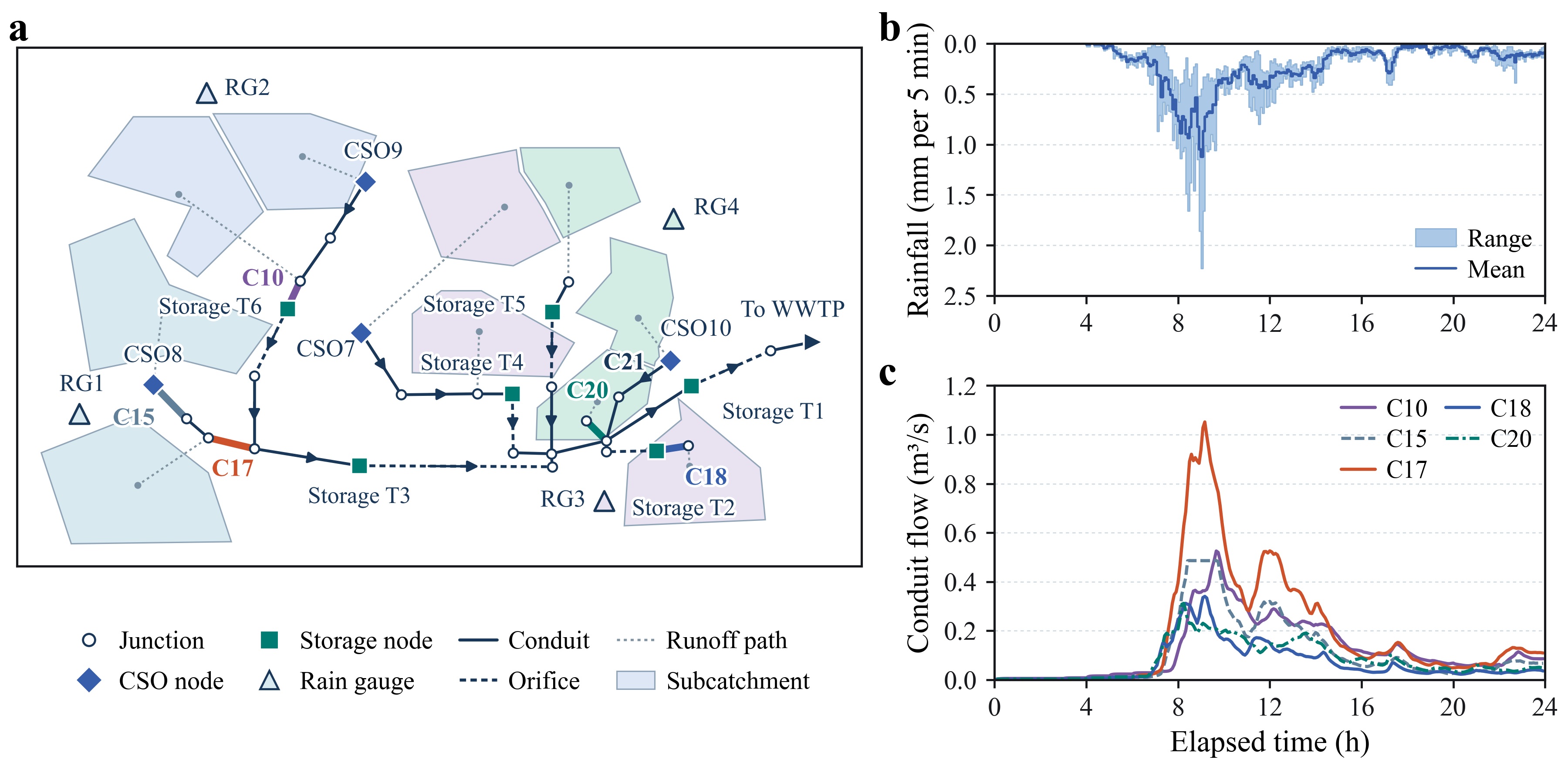}
  \caption{\textbf{The Astlingen drainage network and reference data.} \textbf{(a)} Subcatchments grouped by rain gauge, nominal flow directions and locations of the five calibration conduits. \textbf{(b)} Mean and range of rainfall depths at the four gauges for each 5~min interval. \textbf{(c)} Synthetic reference hydrographs at the five conduits.}
  \label{fig:2}
\end{figure}

The Astlingen benchmark was originally developed for evaluating real-time control strategies in combined sewer systems \citep{Schutze2018Astlingen}.
We used the SWMM implementation of the benchmark \citep{Sun2020MPC} and held the control settings constant.
As shown in Fig.~\ref{fig:2}a, the drainage system comprises ten subcatchments with a total area of 180.2 ha, 23 junctions, 23 conduits with a total length of 6.93 km, six storage nodes and six orifices.
The outfall represents the connection to the wastewater treatment plant (WWTP).
Conduits C15 and C21 convey flow from the combined sewer overflow (CSO) nodes CSO8 and CSO10, respectively.
Along the flow path from CSO8 to Storage~T3, C15 is followed by conduits C16, C17 and C13.
A change in the conveyance capacity of C15 can therefore affect overflow at both CSO8 and Storage~T3.

Fig.~\ref{fig:2}b shows the spatial and temporal variation in rainfall at the four rain gauges.
The rainfall depths were specified at 5~min intervals, with event totals ranging from 40.27 to 64.77~mm.
The timing of the maximum 5~min rainfall depth varied from 08:05 at RG4 to 09:00 at RG1.
The Horton infiltration model and dynamic wave routing were used in SWMM 5.2.4.
To obtain synthetic reference hydrographs for calibration, a separate set of runoff parameters was assigned to the ten subcatchments (Table~\ref{tab:s1}).
In the baseline model, all the subcatchments were fully impervious.
In the reference model, imperviousness varied from 36\% to 58\%, while the characteristic width and surface slope ranged from 140 to 1,100~m and from 0.30\% to 0.55\%, respectively.

The reference hydrographs at the five calibration conduits are shown in Fig.~\ref{fig:2}c.
The peak flow at C20 was 0.312~m\(^{3}\)/s at 08:15.
Although the peaks at C18 and C17 both occurred at 09:10, the corresponding discharges were 0.340 and 1.052~m\(^{3}\)/s, respectively.
The peaks at C10 and C15 occurred 30~min later.
Each hydrograph consisted of 287 flow values at 5~min intervals from 00:05 to 23:55.
No measurement noise was added to the simulated flows.

\subsection{Modelling tasks and evaluation criteria}\label{sec:3.2}

\begin{figure}[!htbp]
  \centering
  \includegraphics[width=\linewidth]{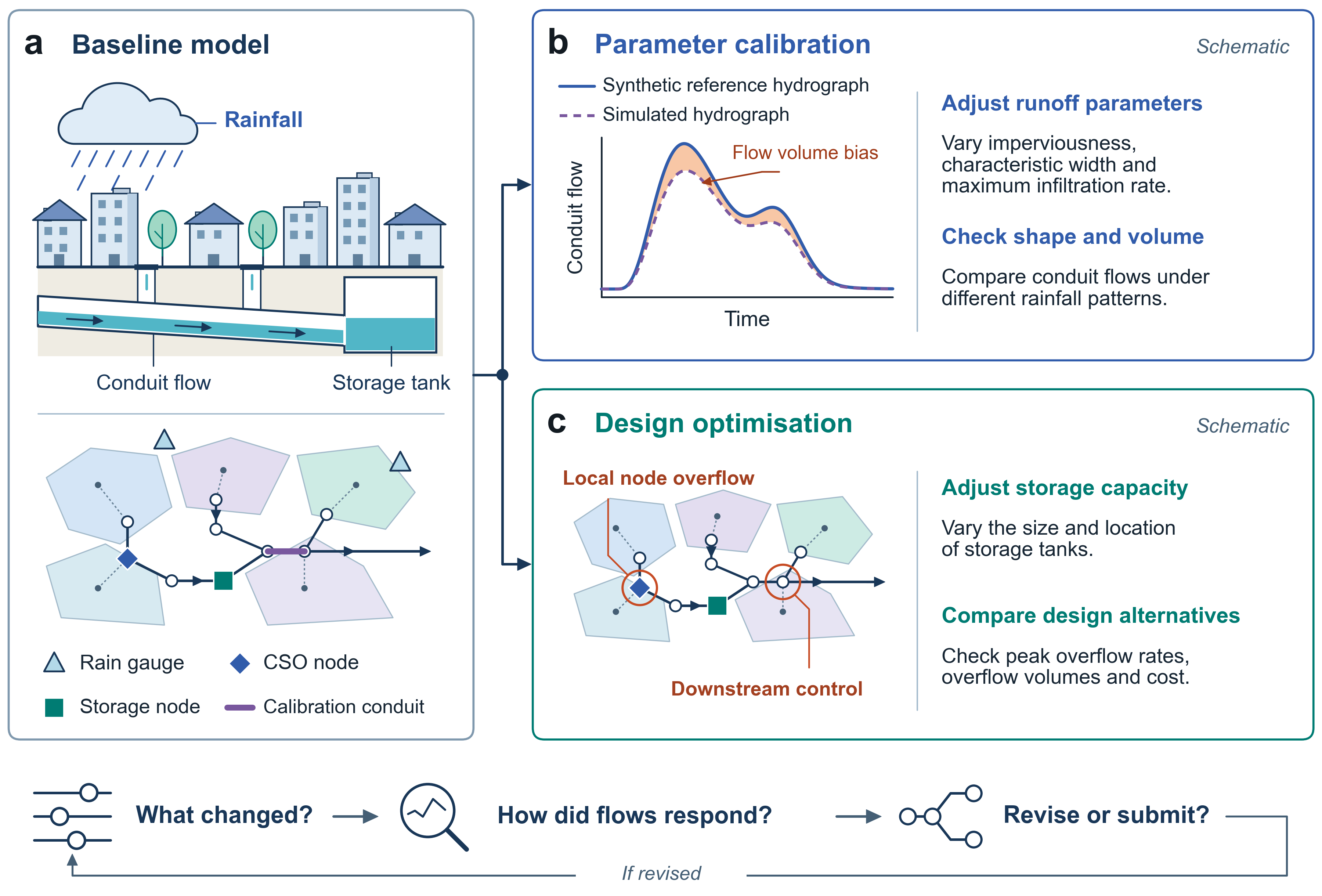}
  \caption{\textbf{Two applications of SWMM-ACE.} \textbf{(a)} Schematic representation of the baseline model. \textbf{(b)} Parameter calibration based on the shape and volume of conduit hydrographs. \textbf{(c)} Design optimisation considering both local overflow and the downstream response.}
  \label{fig:3}
\end{figure}

All six tasks used the same baseline model (Fig.~\ref{fig:3}a).
In Tasks~T1 and T2, the agent adjusted runoff parameters while retaining the network geometry.
In Tasks~T3--T6, the agent modified drainage facilities while keeping the runoff parameters fixed.
Table~\ref{tab:2} summarises the permitted changes and performance criteria.

\begin{table}[!htbp]
  \caption{Modelling tasks and evaluation criteria for the Astlingen drainage network.}
  \label{tab:2}
  \input{tables/tab2}
  \tabnote{ML denotes megalitres, with 1~ML equal to 1,000~m\(^{3}\).}
\end{table}

\subsubsection{Parameter calibration}\label{sec:3.2.1}

To reproduce the five reference hydrographs, the agent could adjust imperviousness, characteristic width, surface slope, surface roughness, depression storage depth and infiltration parameters for each of the ten subcatchments (Table~\ref{tab:s1}).
SWMM-ACE checked the permitted ranges and retained the area, rain gauge and outlet of each subcatchment.

\Needspace{11\baselineskip}
As illustrated in Fig.~\ref{fig:3}b, hydrographs with similar peak flows can differ in cumulative flow volume.
The Nash-Sutcliffe efficiency (NSE) was used to assess the agreement between simulated and reference hydrographs \citep{Nash1970River}, and the percentage bias (PBIAS) was used to quantify the relative error in flow volume \citep{Moriasi2007Model}.
For each conduit and event, the two indices were calculated as:
\input{equations/eq3}
\input{equations/eq4}
where \(Q_t\) and \(R_t\) are the simulated and reference flows at time step \(t\), respectively, \(\bar{R}\) is the mean reference flow and \(n\) is the number of paired values at equal time intervals.
Positive PBIAS indicates overestimation of the flow volume.
The absolute value is taken at each conduit before averaging to prevent errors of opposite signs at different locations from cancelling.

\Needspace{7\baselineskip}
The loss function \(L\) for the calibration event was defined as:
\input{equations/eq5}
where the minimum and mean NSE and the mean \(\overline{\lvert\mathrm{PBIAS}\rvert}\) are calculated across the calibration conduits, with PBIAS expressed as a percentage.
The first term gives additional weight to the conduit with the poorest fit.

Both the Tool-based workflow and SWMM-ACE minimised \(L\) in Eq.~\eqref{eq:5} using the Powell algorithm implemented in SciPy \citep{Powell1964efficient}.
The selected subcatchments shared a common value for each parameter except width and slope, for which common factors were applied to individual baseline values.
The decision variables were scaled to the interval from 0 to 1.
By default, nine parameters were adjusted and the Horton decay coefficient remained fixed.
The relative tolerance was 0.0001.
Each call allowed up to 120 evaluations and returned the parameter set with the lowest loss.

In T1, the minimum NSE criterion limited the extent to which a good fit at one conduit could compensate for a poor fit at another (Table~\ref{tab:2}).
In T2, the final model was evaluated under two additional spatially uniform rainfall events of 64.8~mm over 4~h.
The first had a single peak after 1~h and the second had two peaks after 1 and 3~h.
For each indicator, the mean across the five conduits was calculated for each event and averaged over the two events with equal weights.
Absolute runoff and flow routing continuity errors were each limited to 6.5\% in both tasks.

\subsubsection{Design optimisation}\label{sec:3.2.2}

Under the standard design event, the total network overflow volume was 68.642~ML, of which 4.914~ML occurred at the four CSO nodes.
CSO8 and CSO10 together contributed 4.161~ML, accounting for 84.7\% of the overflow at these four nodes.
Accordingly, Task~T3 focused on reducing overflow at CSO8 and CSO10 within a budget of CNY~1.5 million.
Task~T4 extended the design to all four CSO nodes.
In Task~T5, the peak overflow rates at CSO8 and Storage~T3 were limited simultaneously to examine the effect of upstream modifications on downstream overflow.
Task~T6 included seven stress scenarios in addition to the standard design event.

\Needspace{7\baselineskip}
For each search, the agent selected the pipes to consider for upsizing and the nodes at which storage could be added.
As illustrated in Fig.~\ref{fig:3}c, changing the capacity of an upstream facility can affect the timing and magnitude of the flow reaching a downstream node.
The objective function \(J\) was defined as:
\input{equations/eq6}
where \(V\) is the total network overflow volume and \(F\) is the combined overflow volume at the selected nodes, both in megalitres. \(C\) is the retrofit cost in million CNY. As \(F\) also contributes to \(V\), the second term gives additional weight to reducing overflow at the selected nodes.
Pipe cover and local peak overflow rates were checked separately because neither enters Eq.~\eqref{eq:6}.

Table~\ref{tab:s2} lists the ten nominal sizes permitted for pipe upsizing (DN300 to DN2000) and their unit costs.
For each upsized pipe, we multiplied its full length by the unit cost for its final diameter.
Pipes that retained their baseline diameter incurred no cost.
Additional storage cost CNY~2,800/m\(^{3}\).

Each modified pipe was required to have a positive slope and at least 0.70~m of cover above the crown.
At junctions with a single outgoing pipe, the diameter of an upsized incoming pipe could not exceed that of the outgoing pipe.
Unmodified pipes with insufficient cover could remain in service provided their cover was maintained.
Departures from the recommended design criteria required a written explanation.
To limit the transfer of overflow, the allowable overflow volume at each previously unaffected node was set to zero in Task~T3 and 0.05~ML in Tasks~T4--T6.

Both workflows minimised \(J\) in Eq.~\eqref{eq:6} by discrete coordinate search in Python.
For each selected pipe, the optimiser could retain its current diameter, restore its baseline diameter or test a larger size.
It then varied storage additions from 0 to 3,200~m\(^{3}\) per selected node.
By default, \(F\) included all four CSO nodes.
Each step used the best design so far.
The optimiser made up to two passes and then adjusted storage by 100 or 250~m\(^{3}\), with a limit of 60 evaluations per call.

The Tool-based workflow retained the pipe invert elevations during the search.
SWMM-ACE retained the crown elevations by lowering the pipe inverts by the increase in diameter.
At common junctions, it adjusted the depths and offsets as described in Section~\ref{sec:2.2.1}.
For a junction converted to storage, the surface area was calculated from the specified volume and available depth.
For an existing tank, any capacity gained by lowering the invert was deducted from the requested addition before adjusting the surface area.

The Tool-based workflow added a penalty to \(J\) equal to 50 times the budget overrun expressed in million CNY. SWMM-ACE checked the geometry and cost of each candidate before simulation.
Candidates that violated these constraints were excluded from simulation but counted towards the evaluation limit.
For changes made outside the optimiser, SWMM-ACE reported any budget overrun and required the cost to be reduced before submission.

The seven stress scenarios in Task~T6 were evaluated separately.
Four scenarios were used to examine the effect of the temporal distribution of rainfall.
The rainfall depth and duration were fixed at 64.8~mm and 4~h, respectively.
Three events had a single peak after 1, 2 or 3~h, and the fourth event had two peaks after 1 and 3~h.
The other three scenarios represented a 15\% increase in rainfall intensity, a fixed tailwater level of 11.5~m at the WWTP outfall and a 25\% increase in Manning's roughness coefficient in all conduits.
The total network overflow volume was limited to 97.50~ML in each scenario.

To assess the sensitivity of overflow estimates to the numerical settings, each design was evaluated using standard and refined simulations.
The maximum routing step was reduced from 30 to 5~s, the variable time step factor from 0.75 to 0.50 and the head convergence tolerance from 0.0015 to 0.0005~m.
The two estimates of total network overflow volume were required to agree within 5\% of the standard value.
In Tasks~T3, T4 and T6, an absolute difference of up to 0.25~ML was also accepted.
In Tasks~T3 and T5, both the peak in the standard simulation report and the peak across all routing steps in the refined simulation had to meet the specified limits.
The absolute runoff and flow routing continuity errors were limited to 2.0\% and 4.138\%, respectively, for design optimisation.
The latter limit was one percentage point above the baseline flow routing continuity error.

\subsection{Experimental design}\label{sec:3.3}

Each workflow was evaluated using 11 LLM configurations corresponding to eight model identifiers (Table~\ref{tab:s3}).
The main experiment comprised 264 runs, one for each combination of workflow, task and LLM configuration.
These included 48 pilot runs with the thinking mode of Qwen 4 Max enabled or disabled.
Each run ended on submission or after 20 interaction turns.
A complete response counted as one turn, including responses that led to unsuccessful operations.
Input and output tokens were obtained from the recorded responses, with reasoning tokens counted once.

Four ablation experiments examined the role of individual functions of SWMM-ACE in design optimisation.
The first limited the immediate feedback on constraints and costs.
The second restricted access to hydraulic event data, and the third restricted modelling to a single branch.
In the fourth experiment, the seven stress scenarios were evaluated only after model submission or termination of the run.
The numerical optimisers and independent evaluation criteria were retained in all four experiments.
These experiments comprised a further 88 runs, each paired with a run of SWMM-ACE for the same task and LLM configuration (Table~\ref{tab:3}).
The archived files from all 352 runs were evaluated independently.
Two invalid input files and one unauthorised change to the outfall boundary in the Bare-model workflow were classified as unsuccessful runs.

\subsection{Application of SWMM-ACE}\label{sec:3.4}

\begin{figure}[!htbp]
  \centering
  \includegraphics[width=.855\linewidth]{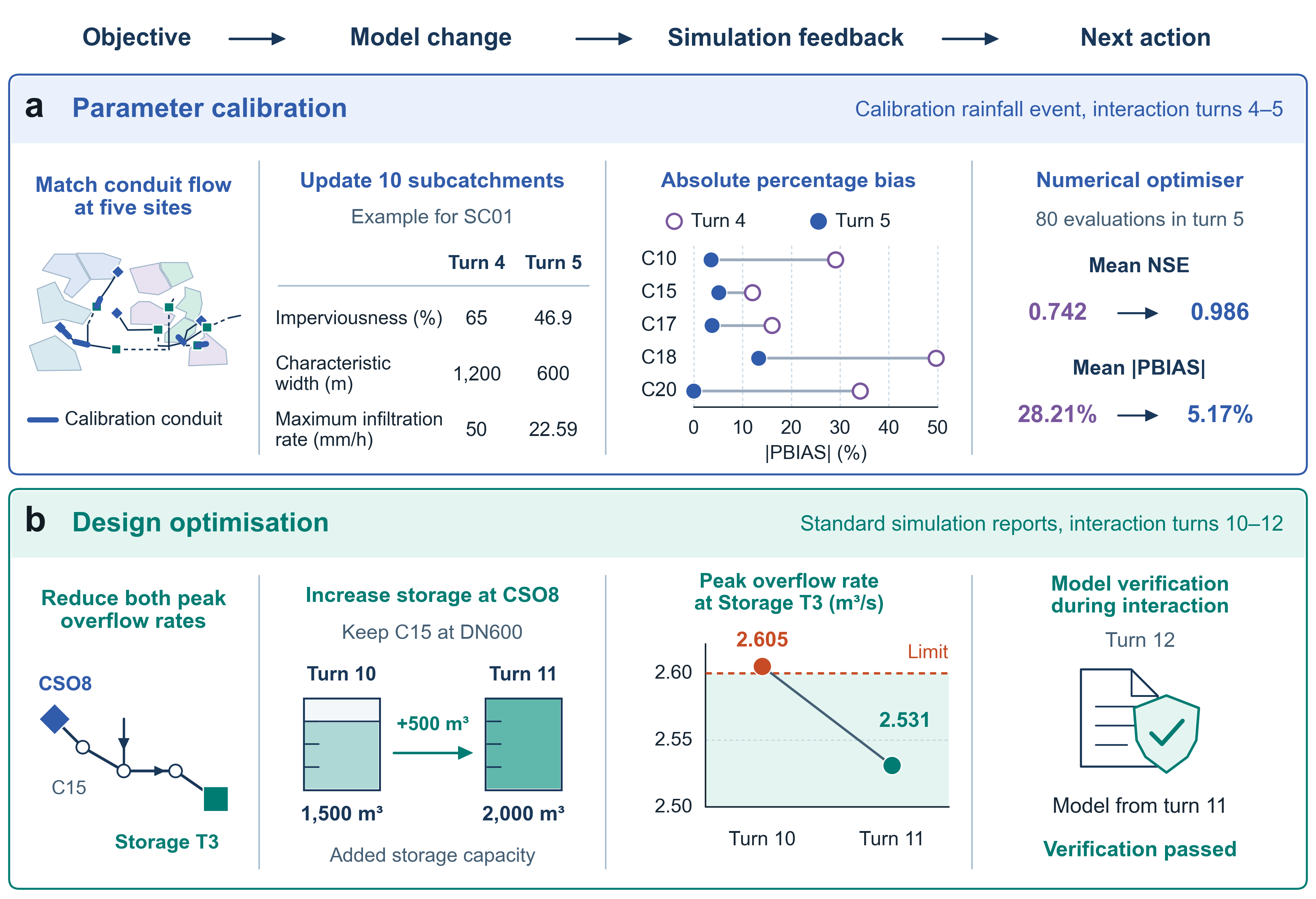}
  \caption{\textbf{Model inputs and simulation feedback available to the agent in SWMM-ACE.} \textbf{(a)} Runoff parameters for SC01 and \(\lvert\mathrm{PBIAS}\rvert\) at five calibration conduits in Task~T2 (DeepSeek Flash\textsuperscript{\textdagger}). \textbf{(b)} Added storage at CSO8 and the peak overflow rate at Storage~T3 from the standard SWMM report in Task~T5 (Qwen 4 Max\textsuperscript{\textdagger}). The dashed line marks the peak limit at Storage~T3. \textsuperscript{\textdagger} denotes a model configuration with thinking mode enabled.}
  \label{fig:4}
\end{figure}

In Task~T2, the agent could adjust runoff parameters for the ten Astlingen subcatchments directly or call the numerical optimiser (Fig.~\ref{fig:4}a).
After either operation, SWMM-ACE returned NSE and PBIAS at C10, C15, C17, C18 and C20, together with mean NSE and mean \(\lvert\mathrm{PBIAS}\rvert\) across the five conduits for the calibration event.

In the Task~T5 example (Fig.~\ref{fig:4}b), the agent varied storage at CSO8 while holding C15 at DN600.
Each request specified the total increase in capacity relative to the baseline.
The agent could compare the peak overflow rates at CSO8 and Storage~T3 in the standard SWMM report with the limits in Table~\ref{tab:2}.
Verification also checked both peaks over all routing steps in the refined simulation.

\begin{figure}[!htbp]
  \centering
  \includegraphics[width=.958\linewidth]{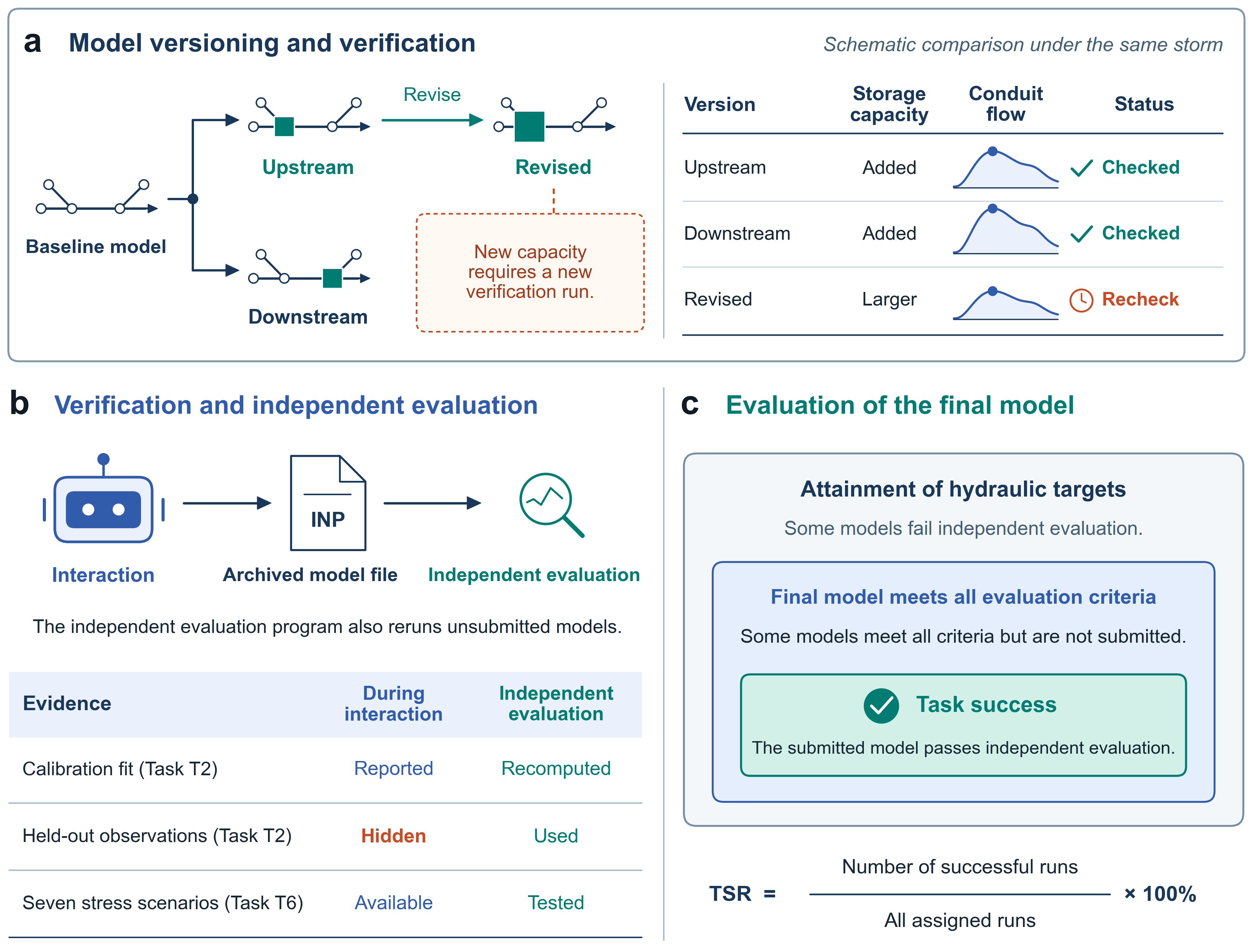}
  \caption{\textbf{Model versioning and evaluation in the case study.} \textbf{(a)} Schematic comparison of storage locations and verification after a change in capacity. \textbf{(b)} Information available during interaction and independent evaluation in Tasks~T2 and T6. \textbf{(c)} Successive requirements for a successful submission in Tasks~T3--T6. The areas of the nested sets are schematic.}
  \label{fig:5}
\end{figure}

To compare alternative storage locations under the same rainfall, the agent could use a separate branch for each location (Fig.~\ref{fig:5}a).
Revising the storage capacity on one branch required a new simulation and verification of that branch alone.

The tasks differed in what the agent could check before submission (Fig.~\ref{fig:5}b).
In T2, we withheld the reference hydrographs for both validation events until independent evaluation.
In T6, SWMM-ACE allowed the agent to request all seven stress tests during design and ran them again at submission.
The fourth ablation deferred these tests until independent evaluation.

For each run, the independent evaluator used the submitted model or, if the agent made no submission, the last candidate (Section~\ref{sec:2.4}).
We assessed the simulation targets for T1 and T2 using the calibration event alone.
For T3--T6, we compared the overflow volumes and, where applicable, the peak rates in the standard SWMM report with the limits in Table~\ref{tab:2}.

Among designs meeting these hydraulic targets, we recorded how many passed all independent checks and how many of those the agent submitted (Fig.~\ref{fig:5}c).
We expressed accepted submissions as a proportion of all designs meeting the hydraulic targets.
We also calculated this proportion for matched runs in which SWMM-ACE and the Tool-based workflow both met the targets for the same task and LLM configuration.

\subsection{Evaluation analysis}\label{sec:3.5}

For each LLM configuration, the paired difference in TSR between SWMM-ACE and each alternative workflow was calculated by giving equal weight to the tasks included in the comparison.
To account for the use of the same configuration across tasks, we resampled the 11 configurations with replacement 10,000 times.
The 2.5th and 97.5th percentiles of the bootstrap distribution provided the 95\% confidence interval (CI) for the difference \citep{Efron1979Bootstrap}.

A two-sided sign-flip test was performed using each configuration as a block.
Under the null hypothesis of no difference in TSR \citep{Winkler2015Multi}, the signs of the 11 block differences were assumed to be independently exchangeable.
All 2,048 sign combinations were enumerated.
Holm's procedure was applied at the 0.05 level separately to the two comparisons with the Tool-based and Skill-based workflows and to the four ablation comparisons \citep{Holm1979simple}.
The comparison with the Bare-model workflow and the analyses by task group were exploratory.
To assess the sensitivity of the comparison to the selection of configurations, we repeated the analysis using the eight model identifiers as blocks and, separately, after excluding the 48 pilot runs.

%% file: tables/tab2.tex
\begingroup%
\fontsize{9.5}{11.4}\selectfont%
\setlength{\tabcolsep}{4.6pt}%
\renewcommand{\arraystretch}{1.06}%
\begin{tabularx}{\linewidth}{@{}>{\raggedright\arraybackslash}p{.226\linewidth}>{\raggedright\arraybackslash}p{.304\linewidth}>{\raggedright\arraybackslash}X@{}}
\toprule
\textbf{Task}
  & \textbf{Input data and permitted~changes}
  & \textbf{Performance criteria} \\
\midrule
T1.~Single-event calibration
  & Runoff parameters. Five reference hydrographs for one rainfall event.
  & Mean NSE \(\geq 0.88\), minimum NSE \(\geq 0.80\) and mean~\(\lvert\mathrm{PBIAS}\rvert\) \(\leq 6\%\). \\
\addlinespace[3.5pt]
T2.~Calibration and validation under different rainfall patterns
  & As in T1, with two held-out events for~validation.
  & Mean NSE \(\geq 0.85\) and mean~\(\lvert\mathrm{PBIAS}\rvert\) \(\leq 8\%\) for calibration, and \(\geq 0.82\) and \(\leq 10\%\), respectively, for~validation. \\
\addlinespace[3.5pt]
T3.~Budget-constrained overflow reduction
  & Pipe upsizing and added storage within a budget of CNY~1.5~million.
  & Network~\(\leq 68.70\)~ML, CSO8~\(+\)~CSO10~\(\leq 1.20\)~ML. Peak at CSO8 \(\leq 0.40\)~m\(^{3}\)/s. \\
\addlinespace[3.5pt]
T4.~Coordinated network~upgrades
  & Pipe upsizing and added storage within a budget of CNY~4.5~million.
  & Network~\(\leq 67.80\)~ML, combined volume at \mbox{CSO7--CSO10} \(\leq 0.60\)~ML. \\
\addlinespace[3.5pt]
T5.~Control of upstream and downstream overflow~peaks
  & Pipe upsizing and added storage within a budget of CNY~6~million.
  & Network~\(\leq 68.55\)~ML, CSO8~\(+\)~CSO10~\(\leq 0.50\)~ML. Peaks at CSO8 and Storage~T3~\(\leq 0.25\) and~2.60~m\(^{3}\)/s, respectively. \\
\addlinespace[3.5pt]
T6.~Evaluation of retrofit performance under stress~scenarios
  & Pipe upsizing and added storage within a budget of CNY~18~million.
  & Network~\(\leq 63.50\)~ML, combined volume at \mbox{CSO7--CSO10} \(\leq 1.00\)~ML. Network~\(\leq 97.50\)~ML in~each~stress~scenario. \\
\bottomrule
\end{tabularx}%
\endgroup%

%% file: equations/eq3.tex
\begin{equation}
  \mathrm{NSE}
  = 1 - \frac{\displaystyle\sum_{t=1}^{n} (Q_t - R_t)^2}
             {\displaystyle\sum_{t=1}^{n} (R_t - \bar{R})^2}
  \label{eq:3}
\end{equation}

%% file: equations/eq4.tex
\begin{equation}
  \mathrm{PBIAS}
  = \frac{\displaystyle\sum_{t=1}^{n} (Q_t - R_t)}
         {\displaystyle\sum_{t=1}^{n} R_t}
    \times 100\%
  \label{eq:4}
\end{equation}

%% file: equations/eq5.tex
\begin{equation}
  L = (1 - \mathrm{NSE}_{\min})
    + (1 - \overline{\mathrm{NSE}})
    + 0.05\,\overline{\lvert\mathrm{PBIAS}\rvert}
  \label{eq:5}
\end{equation}

%% file: equations/eq6.tex
\begin{equation}
  J = V + 8F + 0.02C
  \label{eq:6}
\end{equation}

%% file: sections/results.tex
\FloatBarrier
\section{Results and discussion}\label{sec:4}

\subsection{Task success across workflows}\label{sec:4.1}

\begin{figure}[!htbp]
  \centering
  \includegraphics[width=\linewidth]{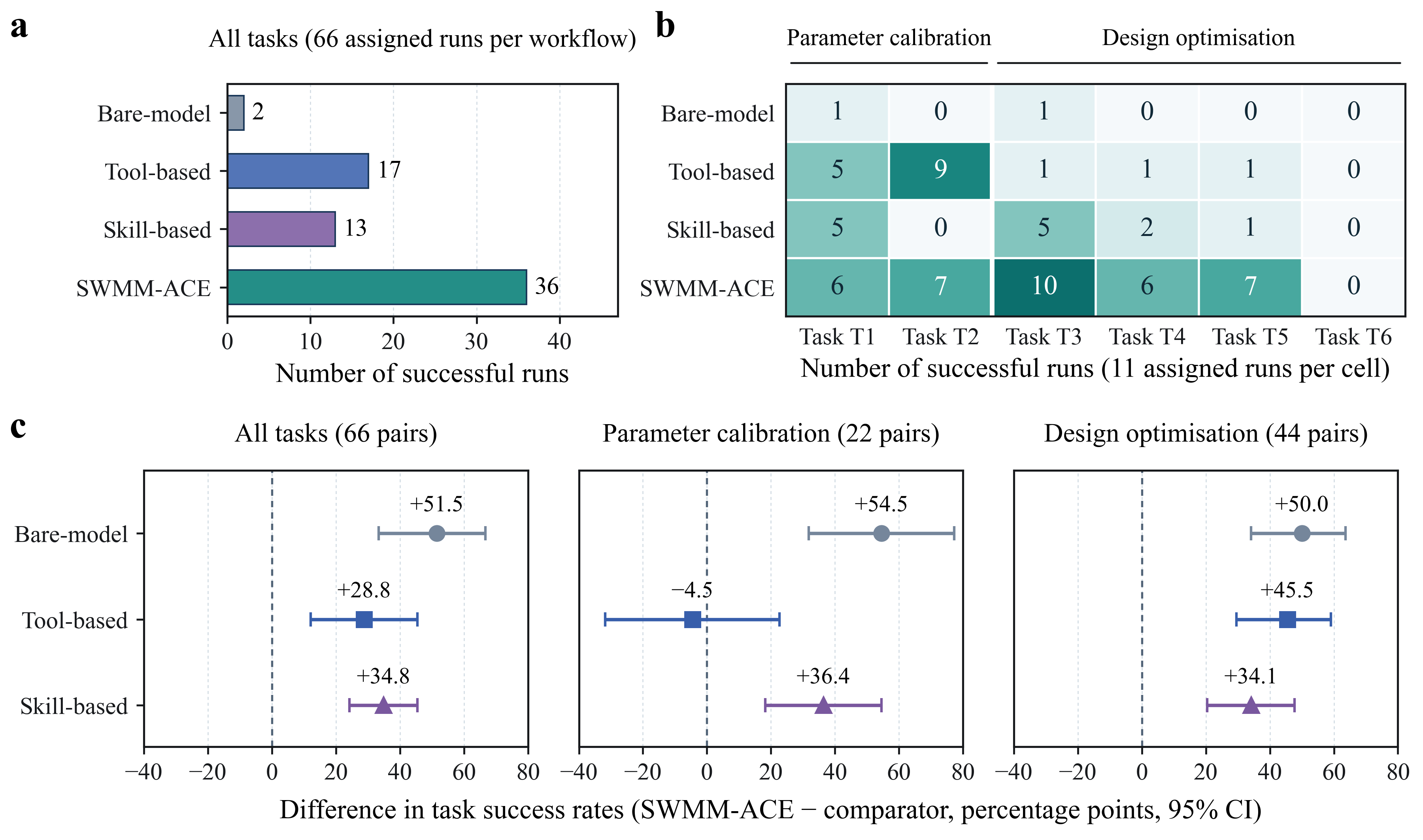}
  \caption{\textbf{Performance of the four workflows.} \textbf{(a)} Successful runs out of 66 per workflow. \textbf{(b)} Successful runs out of 11 per task. \textbf{(c)} Differences in TSR between SWMM-ACE and each comparator.}
  \label{fig:6}
\end{figure}

The four workflows differed in how much of the modelling procedure the agent had to implement and verify.
To examine how this affected task completion, we first compared the number of submitted models that passed independent evaluation.
Fig.~\ref{fig:6} presents the results for all six tasks and for the two applications separately.

SWMM-ACE achieved the highest overall TSR, with 36 successful runs out of 66 (54.5\%), followed by the Tool-based, Skill-based and Bare-model workflows with 17 (25.8\%), 13 (19.7\%) and two (3.0\%), respectively (Fig.~\ref{fig:6}a).
The distribution of successful runs across tasks differed substantially between workflows (Fig.~\ref{fig:6}b).
Parameter calibration accounted for 14 of the 17 successful runs with predefined tools, whereas design optimisation accounted for 23 of the 36 with SWMM-ACE. The largest difference occurred in Task~T3, where ten of the 11 LLM configurations succeeded with SWMM-ACE and only one succeeded with the Tool-based workflow.
None of the workflows completed Task~T6 successfully.

As shown in Fig.~\ref{fig:6}c, the overall TSR of SWMM-ACE exceeded that of the Skill-based workflow by 34.8 percentage points (95\% CI 24.2 to 45.5, adjusted \(P = 0.0039\)) and that of the Tool-based workflow by 28.8 percentage points (95\% CI 12.1 to 45.5, adjusted \(P = 0.0195\)).
The difference between SWMM-ACE and the Tool-based workflow remained significant when the eight model identifiers were used as blocks (adjusted \(P = 0.0156\)).
Excluding the 48 pilot runs gave a difference of 31.5 percentage points (95\% CI 13.0 to 48.1).

Although SWMM-ACE and the Tool-based workflow used the same numerical search algorithms, their relative performance varied with the task.
The difference in TSR was \(-4.5\) percentage points for calibration (95\% CI \(-31.8\) to 22.7) and 45.5 percentage points for design optimisation (95\% CI 29.5 to 59.1).
Design optimisation accounted for two-thirds of the runs and largely determined the overall difference.

The agent submitted 37 models with SWMM-ACE and 55 with predefined tools.
Of these, 36 and 17, respectively, passed independent evaluation.
The only unsuccessful submission with SWMM-ACE failed under rainfall conditions withheld during calibration.
With predefined tools, 32 of the 38 unsuccessful submissions were designs.
For the two workflows using the same search algorithms, the largest difference in task success thus occurred where SWMM-ACE assumed responsibility for checking several related inputs after each revision.

\subsection{Calibration across rainfall events}\label{sec:4.2}

\begin{figure}[!htbp]
  \centering
  \includegraphics[width=\linewidth]{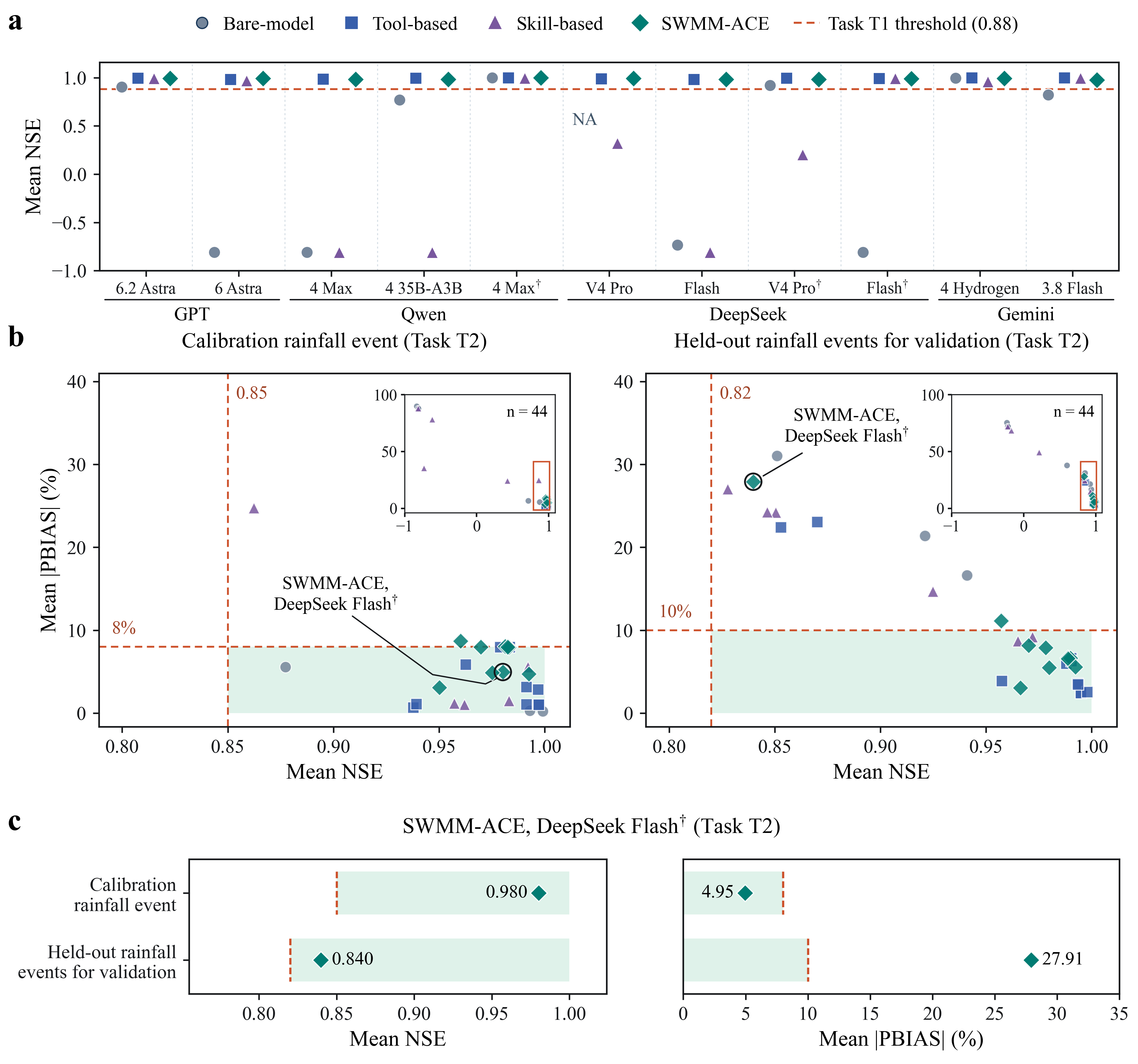}
  \caption{\textbf{Performance of the calibrated models.} \textbf{(a)} Mean NSE in Task~T1. The upper and lower rows indicate the model variant and family. NA denotes an invalid input file. \textbf{(b)} Mean NSE and mean \(\lvert\mathrm{PBIAS}\rvert\) for calibration and validation in Task~T2. Insets show all 44 runs. \textbf{(c)} Model submitted with SWMM-ACE using DeepSeek Flash\textsuperscript{\textdagger}, circled in (b). \textsuperscript{\textdagger} denotes a model configuration with thinking mode enabled.}
  \label{fig:7}
\end{figure}

For parameter calibration, the agent selected a set of runoff parameters on the basis of the simulated hydrographs at five conduits.
In Task~T1, the agent had access to all the information required for evaluation.
In Task~T2, only the calibration event was available during interaction.
Fig.~\ref{fig:7} compares the results for the two tasks.

For the single rainfall event in Task~T1, both SWMM-ACE and the Tool-based workflow achieved a mean NSE above 0.88 in all 11 runs (Fig.~\ref{fig:7}a).
The corresponding medians were 0.989 and 0.994.
Seven and ten models, respectively, also met the criteria for minimum NSE and mean \(\lvert\mathrm{PBIAS}\rvert\).
Three of the ten models obtained with the Tool-based workflow contained parameters outside the permitted ranges.
This left seven acceptable models in each workflow, of which the agent submitted six with SWMM-ACE and five with the Tool-based workflow.

Across the four workflows, 27 of the 44 final models in Task~T2 met both criteria for the calibration event (Fig.~\ref{fig:7}b).
All 27 retained a mean NSE above 0.82 during validation, but ten exceeded the 10\% limit on mean \(\lvert\mathrm{PBIAS}\rvert\).
The remaining 17 models passed independent evaluation and the agent submitted 16 of them.
Thus, the principal difficulty in transferring the calibrated parameters to the two additional events was reproducing the flow volume.

In the SWMM-ACE run with DeepSeek Flash in thinking mode, the agent adjusted runoff parameters across all ten subcatchments in turn 4 and called the optimiser in turn 5 (Fig.~\ref{fig:4}a).
After 80 function evaluations, mean NSE rose from 0.742 to 0.986 and mean \(\lvert\mathrm{PBIAS}\rvert\) fell from 28.21\% to 5.17\%.
At C18, the model still overestimated flow volume by 13.32\%.

After further revisions, the submitted model had a mean NSE of 0.980 and a mean \(\lvert\mathrm{PBIAS}\rvert\) of 4.95\% for the calibration event (Fig.~\ref{fig:7}c).
During validation, mean NSE decreased to 0.840 and mean \(\lvert\mathrm{PBIAS}\rvert\) increased to 27.91\%.
The model overestimated flow volume at all five conduits in both events.
At C18, PBIAS increased from 14.75\% during calibration to 56.96\% and 54.84\% during the early-peaking and double-peaked events, respectively.
The corresponding NSE values fell from 0.951 to 0.600 and 0.526.
At C15, the volume errors were 8.10\% and 5.68\%, and both validation NSE values exceeded 0.97.

\Needspace{7\baselineskip}
NSE reflects the combined effects of bias, variability and correlation between simulated and reference flows \citep{Gupta2009Decomposition}.
In this case, the high NSE at C15 partly offset the poor fit at C18 when the values were averaged across conduits.
The mean NSE consequently met the validation criterion despite the large volume error at C18.
The differences in volume bias between events are consistent with earlier findings that the choice of calibration events affects the accuracy of simulated runoff volumes and peak flows differently \citep{Assaf2025Optimizing,Broekhuizen2020Event}.

The agent used the numerical optimiser in 21 of the 22 calibration runs with SWMM-ACE and in 19 with the Tool-based workflow.
In Task~T2, seven models submitted with SWMM-ACE and nine submitted with the Tool-based workflow passed independent evaluation.
The scope for improving calibration through the interface depended on the source of error.
SWMM-ACE could identify a parameter outside its permitted range as soon as the agent proposed a change.
At C18, the feedback helped locate the volume error for the calibration event, but only the independent hydrographs revealed how much this error increased under other rainfall patterns.

\Needspace{7\baselineskip}
\subsection{Hydraulic performance and design acceptance}\label{sec:4.3}

\begin{figure}[!htbp]
  \centering
  \includegraphics[width=\linewidth]{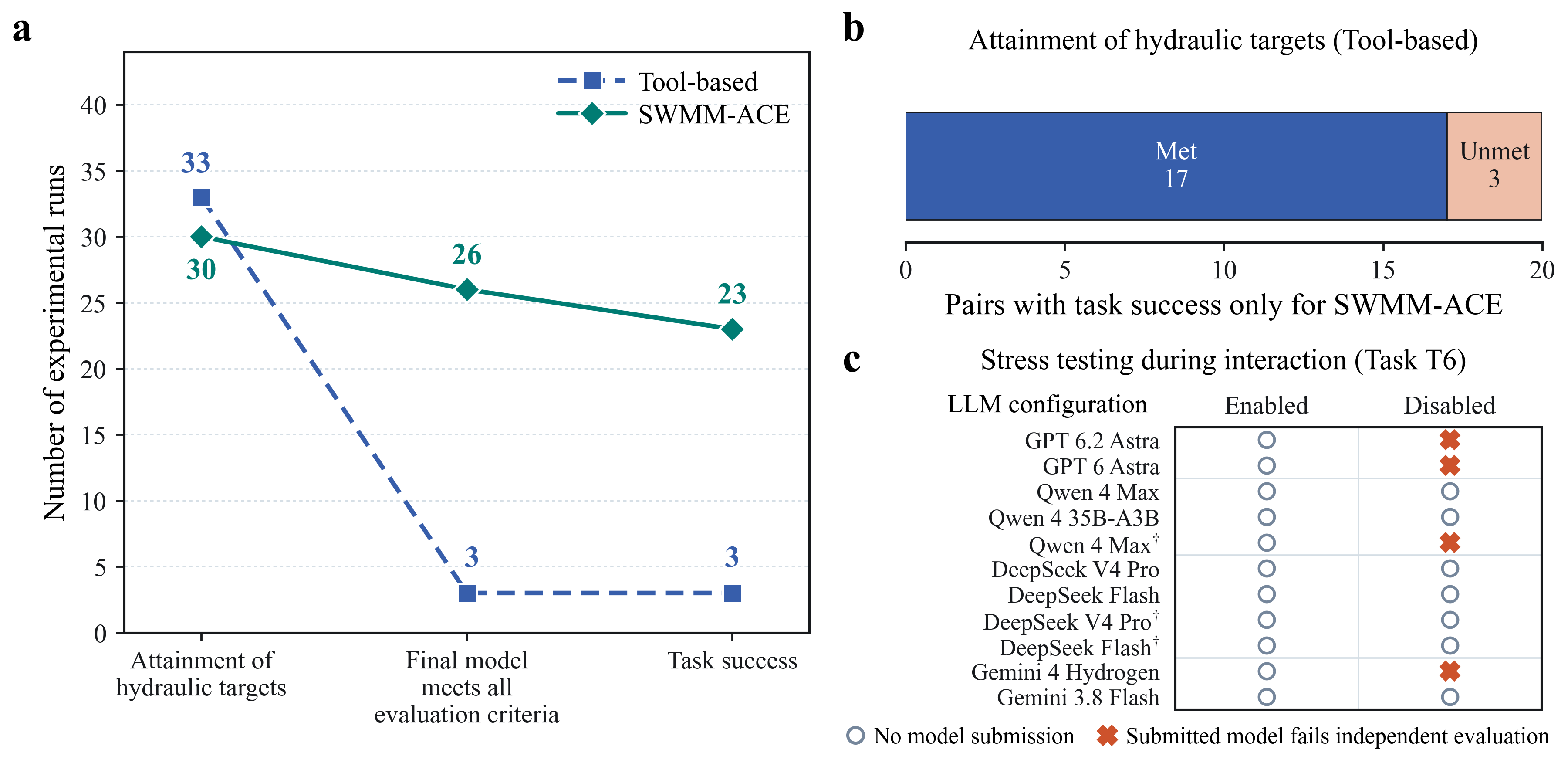}
  \caption{\textbf{Hydraulic performance and task success in design optimisation.} \textbf{(a)} Number of final designs meeting each condition in Fig.~\ref{fig:5}c. \textbf{(b)} Hydraulic performance of the Tool-based workflow in the 20 pairs in which only SWMM-ACE succeeded. \textbf{(c)} Submissions in Task~T6 with stress testing during interaction enabled or disabled. Each row represents one LLM configuration. \textsuperscript{\textdagger} denotes a configuration with thinking mode enabled.}
  \label{fig:8}
\end{figure}

In design optimisation, both workflows had access to the geometric requirements and cost data throughout the search.
They differed in when and how the proposed modifications were checked.
Fig.~\ref{fig:8} compares the two workflows at three stages of the evaluation, from attainment of the hydraulic targets to compliance with all engineering requirements and submission of an acceptable design.

The Tool-based workflow met the hydraulic targets in 33 of the 44 runs, compared with 30 for SWMM-ACE (Fig.~\ref{fig:8}a).
The ranking reversed when the same designs were assessed against all the requirements.
Only three of the 33 designs obtained with the Tool-based workflow passed independent evaluation, and the agent submitted all three.
With SWMM-ACE, 26 of the 30 designs passed and the agent submitted 23.
Thus, among runs that met the hydraulic targets, the proportion that resulted in an accepted submission was 9.1\% for the Tool-based workflow and 76.7\% for SWMM-ACE.

Both workflows met the hydraulic targets in 25 pairs of runs for the same task and LLM configuration.
Within these pairs, 22 designs obtained with SWMM-ACE and three obtained with the Tool-based workflow passed independent evaluation.
The agent submitted 20 and three of these designs, respectively.
In 17 of the 20 pairs in which only SWMM-ACE succeeded, the Tool-based workflow had already met the hydraulic targets (Fig.~\ref{fig:8}b).
The advantage of SWMM-ACE therefore lay mainly in obtaining an acceptable design once the hydraulic targets had been met.

In storm sewer design, pipe diameters, slopes and crown elevations can be optimised jointly to minimise cost \citep{Alfaisal2021Optimization} Task~T3 illustrates how the treatment of these geometric relationships during model updates (L0) affected design acceptance.
Both workflows met the hydraulic targets in all 11 runs and the agent submitted designs for the same ten LLM configurations.
All ten submissions with SWMM-ACE passed, compared with one with the Tool-based workflow.
Insufficient cover over C21 was the sole reason for eight of the nine rejections.
The ninth design also connected the enlarged pipe to a smaller downstream pipe.
Enlarging C15 to DN800 at a fixed invert left 1.20~m of cover (Fig.~\ref{fig:s1}a).
At C21, the original cover was only 0.56~m.
Enlarging the pipe to DN500 at a fixed invert reduced the cover to 0.50~m (Fig.~\ref{fig:s1}c).
Even at a fixed crown elevation, the enlarged pipe would fall 0.14~m short of the required cover.
The original pipe could remain in service, and all 11 final designs obtained with SWMM-ACE retained its diameter.

Insufficient cover at C21 was also common across the design tasks.
In 23 of the 66 pairs, at least one final model had insufficient cover over the modified pipe.
Excluding these pairs in a post hoc analysis left all 22 calibration pairs and 21 of the 44 design pairs.
In this subset, SWMM-ACE and the Tool-based workflow achieved 21 and 17 successful runs, respectively.
The difference in TSR decreased from 28.8 to 9.3 percentage points.

A change in pipe diameter could also affect compliance with the budget.
In Task~T4, eight designs obtained with the Tool-based workflow met the hydraulic targets.
Seven violated the geometric requirements and six of these also failed the cost assessment.
All six designs that met the hydraulic targets with SWMM-ACE passed independent evaluation and were submitted.
The same constraints could be used to screen candidates before simulation.
Across the design tasks, we identified 139 distinct modifications that both workflows considered for the same initial model, task and LLM configuration (Fig.~\ref{fig:s1}b).
The Tool-based workflow simulated all 139.
SWMM-ACE excluded 38 on geometric grounds and 11 on cost grounds.
These checks avoided 49 simulations of candidates that the Tool-based optimiser ultimately discarded.

The effect of the cost constraint was particularly clear in Task~T5, where each workflow met the hydraulic targets in nine runs.
All nine designs obtained with SWMM-ACE passed independent evaluation and seven were submitted.
Only one of the nine designs obtained with the Tool-based workflow passed the cost assessment.
Four exceeded the budget.
The other four specified either 700 or 900~mm for C15.
Neither diameter was listed in the cost schedule (Table~\ref{tab:s2}).

The peak flow criterion in Task~T5 illustrates why the method of extraction is part of the analysis of simulation results (L1).
For the intermediate design in Fig.~\ref{fig:s2}, the maximum overflow rate at Storage~T3 sampled at approximately 60~s intervals was 0.11 L/s below the limit.
The maximum over all routing steps in the same simulation was 1.39 L/s above it.
With refined routing settings, the latter estimate fell to 7.81 L/s below the limit.
The routing steps revealed a peak missed by sampling, whereas refinement changed the simulated response itself.

In Task~T5, the agent compared alternative designs on separate branches (L2).
In the run with Qwen 4 Max in thinking mode (Fig.~\ref{fig:s3}), enlarging C15 to DN1200 eliminated overflow at CSO8 but increased the peak at Storage~T3 from 1.721 to 2.935~m\(^{3}\)/s.
On another branch, the agent held C15 at DN600 and increased the storage addition at CSO8 from 1,500 to 2,000~m\(^{3}\) between turns 10 and 11.
The additional 500~m\(^{3}\) eliminated overflow at CSO8 and raised the cost from CNY~4.395 million to CNY~5.795 million.

The revised design met the 2.60~m\(^{3}\)/s limit at Storage~T3 in both simulations.
The peak fell from 2.605 to 2.531~m\(^{3}\)/s in the standard SWMM reports (Fig.~\ref{fig:4}b) and from 2.619 to 2.547~m\(^{3}\)/s across all routing steps in the refined simulations (Fig.~\ref{fig:s3}).
The checksum of the revised file remained unchanged through verification in turn 12 and submission in turn 13.

With the same LLM configuration, the Tool-based workflow yielded a lower downstream peak of 2.048~m\(^{3}\)/s in the refined simulation.
However, the cost of CNY~15.010 million exceeded the budget of CNY~6 million and the cover over C21 was insufficient.

In Task~T6, the agent could examine the effects of adverse boundary conditions before submitting a design for verification (L3).
Four designs obtained with SWMM-ACE met the requirements for the standard event and six of the seven stress scenarios.
At a tailwater level of 11.5~m, all 11 designs exceeded the network overflow limit of 97.50~ML, with a median volume of 1,422.9~ML (Fig.~\ref{fig:s4}a).
SWMM-ACE blocked four submission attempts by three LLM configurations (Fig.~\ref{fig:s4}b).
When stress testing was deferred to independent evaluation (Fig.~\ref{fig:8}c), the agent submitted four designs, all of which failed only under high tailwater.

These results distinguish the role of engineering checks during model revision from that of verification at submission.
In Tasks~T3--T5, all 26 hydraulically satisfactory designs obtained with SWMM-ACE met the remaining requirements, compared with three of 28 obtained with predefined tools.
The agent submitted 23 of the 26 designs, all successfully on the first attempt.
The difference in acceptance was therefore already evident before submission.
In Task~T6, verification prevented unsuccessful submissions, but neither setting yielded an acceptable design.

\subsection{Feedback and computational effort}\label{sec:4.4}

\begin{figure}[!htbp]
  \centering
  \includegraphics[width=\linewidth]{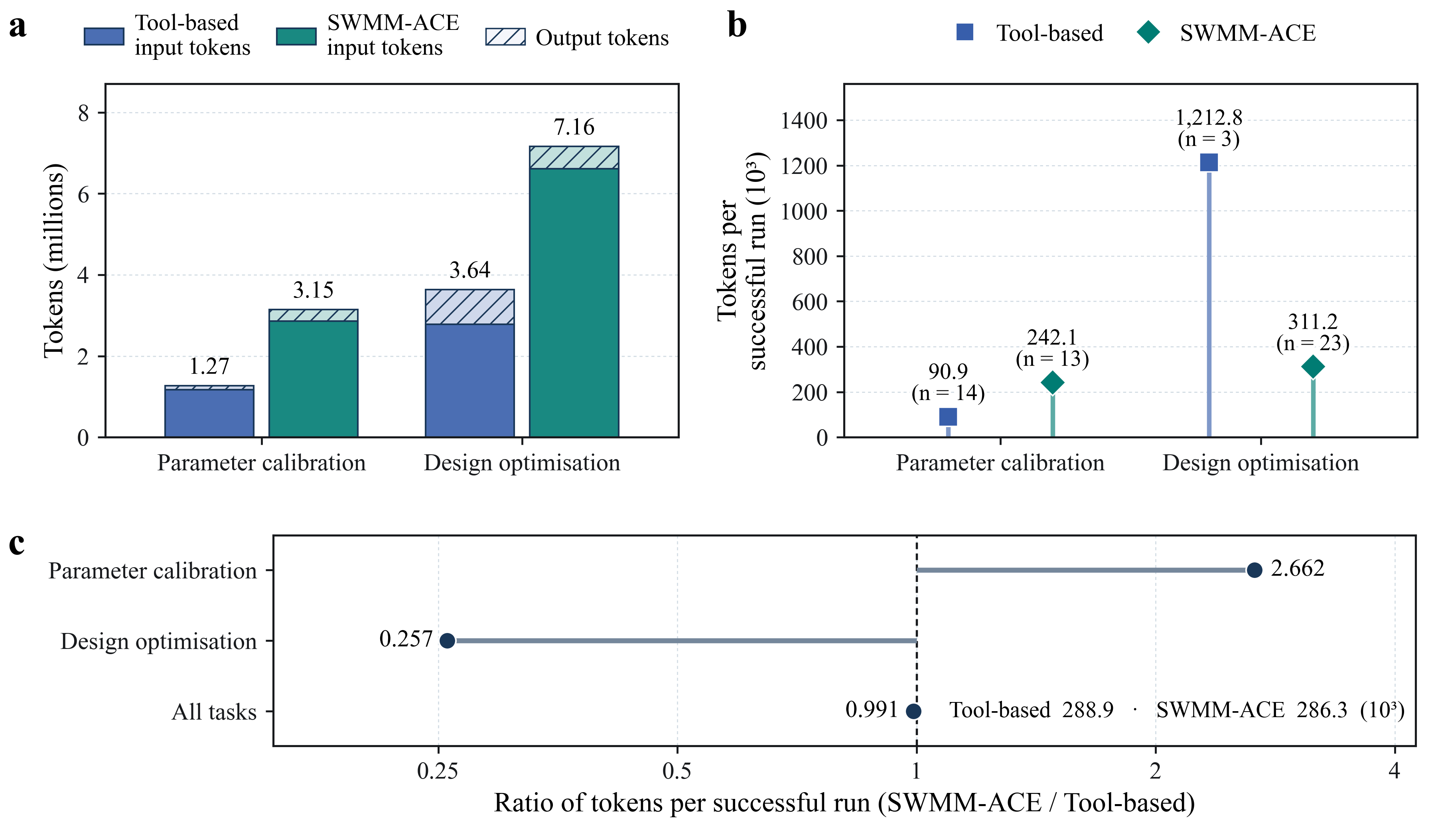}
  \caption{\textbf{Token use for calibration and design optimisation.} \textbf{(a)} Total input and output tokens for all assigned runs. \textbf{(b)} Total tokens divided by the number of successful runs (n). \textbf{(c)} Ratio of tokens per successful run for SWMM-ACE to that for the Tool-based workflow. The dashed line indicates equal token use.}
  \label{fig:9}
\end{figure}

Checking each revision and comparing model versions can increase the amount of information exchanged between the agent and the software.
The cost of this interaction needs to be assessed alongside the proportion of tasks completed successfully\citep{Kapoor2025AI}.
Fig.~\ref{fig:9} therefore compares total token use and token use per successful run.

The median number of interaction turns was 18 with SWMM-ACE and 9.5 with the Tool-based workflow for calibration.
For design optimisation, the corresponding medians were 20 and 17.
SWMM-ACE used 3.15 million tokens for calibration and 7.16 million for design optimisation, compared with 1.27 and 3.64 million, respectively, for the Tool-based workflow (Fig.~\ref{fig:9}a).
The additional tokens in design optimisation were attributable to the input supplied to the LLM. Input tokens increased from 2.78 to 6.61 million, whereas output tokens decreased from 0.86 to 0.55 million.

The additional interaction had different implications for the two applications (Fig.~\ref{fig:9}b).
With similar numbers of successful calibrations, SWMM-ACE used 2.66 times as many tokens per successful calibration as the Tool-based workflow.
In design optimisation, the larger number of accepted submissions with SWMM-ACE more than offset the increase in total token use.
Dividing the totals by 23 and three successful runs, respectively, gave 0.31 and 1.21 million tokens per successful run.
The ratio fell to 0.26.
Pooling the six tasks gave a ratio of 0.99 (Fig.~\ref{fig:9}c), concealing the opposite trends in the two applications.

The two workflows also differed in the amount of numerical work performed within the 20 interaction turns.
During design optimisation, the numerical optimiser simulated 935 candidate designs with SWMM-ACE and 6,594 with the Tool-based workflow.
A single request could initiate a search over several candidates, some of which SWMM-ACE excluded before simulation (Fig.~\ref{fig:s1}b).
Thus, the greater volume of information exchanged with SWMM-ACE was accompanied by fewer calls to SWMM within the optimiser.

One use of the additional interaction was to compare model versions.
With SWMM-ACE, the agent retained separate branches in 13 of the 44 design runs and only one of the 22 calibration runs.
In Fig.~\ref{fig:s3}, for example, the agent could examine the downstream effects of additional storage while retaining the earlier design with a larger pipe.
To examine the contribution of this and other functions to task completion, we compared the full environment with each of the four restricted versions (Table~\ref{tab:3}).

\begin{table}[!htbp]
  \caption{Effect of restricting individual functions of SWMM-ACE on task success in design optimisation.}
  \label{tab:3}
  \input{tables/tab3}
  \tabnote{The difference is the TSR of SWMM-ACE minus that of the corresponding ablation, in percentage points (pp). In A4, all paired differences were zero. \(P\) values were adjusted using Holm's procedure.}
\end{table}

With a single branch, the number of successful runs decreased from 13 to 11 in Tasks~T4--T6.
Restricting access to hydraulic event data reduced the number from 17 to 15 in Tasks~T3 and T5.
Limiting immediate feedback on geometry and cost while retaining the constraint checks gave 16 successful runs in both settings.
Deferring stress testing changed which designs were submitted in Task~T6 (Fig.~\ref{fig:8}c), but the TSR remained zero.
After adjustment for multiple comparisons, none of the four restrictions produced a statistically significant difference in TSR.

In calibration, the reference hydrographs and the objective function provided the optimiser with a direct measure of fit, consistent with the performance of predefined tools in earlier SWMM applications \citep{Wang2026Towards}.
In design optimisation, a lower objective function value could coincide with insufficient pipe cover or an excessive downstream peak.
A similar distinction between solution quality and the reliability of the optimisation procedure has been observed in water distribution networks \citep{Wang2027Where}.
In SWMM-ACE, the agent could use the checks on pipe cover and downstream peaks to revise a design even when the objective function indicated an improvement.

\subsection{Limitations and future work}\label{sec:4.5}

A central issue in the transition from human-computer interaction to an agent-computer interface is which engineering procedures should be native to the modelling software.
In developing SWMM-ACE, we redesigned the interaction layer of SWMM so that a single request to modify a component initiates the related input adjustments and engineering checks.
The four layers link these operations to the simulated response and verification record for each model version.

First, the engineering relationships incorporated into SWMM-ACE were evaluated on a single combined sewer system.
Some checks require information specific to the project.
For example, the software can calculate pipe cover from the ground elevation, invert elevation and pipe diameter, whereas the minimum permissible cover can differ between footways and carriageways \citep{Ding2026multi}.
Testing the ACI across different drainage systems would help distinguish the physical relationships that can be built into each operation from the criteria that engineers need to specify locally.

Second, the reference hydrographs were generated with the same model structure used for calibration.
With field data, discrepancies between simulated and measured flows may also reflect uncertainty in rainfall and discharge measurements \citep{Dotto2014Impacts}.
Future studies could provide the agent with observations from several storms and use independent events to assess whether revisions that reduce the volume bias at one location also improve predictions under other rainfall patterns.

Finally, we used a single LLM agent within a Python interaction loop and evaluated each combination of task, workflow and LLM configuration once.
LangChain has been used to coordinate multiple agents in assessing the resilience of water distribution systems through hydraulic simulation \citep{Mu2026WDS}.
We plan to develop a multi-agent workflow for SWMM-ACE using LangChain or a similar framework.
One agent could propose revisions and another could analyse their hydraulic effects.
A third could review the verification records and refer unmet requirements back to the first agent.
SWMM-ACE would ensure that all three agents assess the same model version.
Repeated comparisons under matched token and simulation budgets would show whether collaboration increases the proportion of hydraulically satisfactory designs that are submitted and pass independent evaluation.

%% file: tables/tab3.tex
\begingroup%
\fontsize{9.5}{11.4}\selectfont%
\setlength{\tabcolsep}{5pt}%
\renewcommand{\arraystretch}{1.08}%
\renewcommand{\tabularxcolumn}[1]{m{#1}}%
\begin{tabularx}{\linewidth}{@{}>{\raggedright\arraybackslash}Xccccc@{}}
\toprule
\textbf{Restricted function} & \textbf{Tasks} & \textbf{Full} & \textbf{Ablated} & \makecell[c]{\textbf{Difference in TSR, pp} \\ \textbf{(95\% CI)}} & \textbf{Adjusted \(P\)} \\
\midrule
A1.~Limited immediate feedback on constraints~and~costs & T3, T4 & 16/22 & 16/22 & \makecell[c]{0.0 \\ (\(-13.6\) to 13.6)} & 1.00 \\
\addlinespace[3.5pt]
A2.~Restricted access to hydraulic event data & T3, T5 & 17/22 & 15/22 & \makecell[c]{9.1 \\ (\(-9.1\) to 27.3)} & 1.00 \\
\addlinespace[3.5pt]
A3.~Modelling with a single branch & T4--T6 & 13/33 & 11/33 & \makecell[c]{6.1 \\ (0.0 to 15.2)} & 1.00 \\
\addlinespace[3.5pt]
A4.~Stress testing only at final evaluation & T6 & 0/11 & 0/11 & \makecell[c]{0.0 \\ (0.0 to 0.0)} & 1.00 \\
\bottomrule
\end{tabularx}%
\endgroup%

%% file: sections/conclusions.tex
\section{Conclusions}\label{sec:5}

This study developed SWMM-ACE to support the transition from human-computer interaction to an agent-computer interface in urban drainage systems.
In conventional SWMM applications, engineers determine which inputs must change together and which checks a revision requires.
The proposed ACI incorporates these engineering relationships into the software.
The LLM agent selects the modelling action, interprets the simulated response and decides whether to revise or submit the model.

The four layers of SWMM-ACE link model updates, analysis of simulation results, comparison of alternatives and verification at submission.
For example, when the agent specifies an increase in storage capacity relative to the baseline, SWMM-ACE adjusts the related inputs and reports the local and downstream responses.
Linking the simulation results and costs to each model version allows the agent to compare alternatives under the same rainfall conditions.
SWMM-ACE then verifies the version selected for submission.

On the Astlingen network, the Tool-based workflow met the hydraulic targets more often, yet SWMM-ACE yielded more accepted designs.
In the 25 pairs of runs in which both workflows met these targets, the agent submitted 20 acceptable designs with SWMM-ACE and three with predefined tools.
The main difference lay in satisfying the geometric and budget constraints while maintaining the required hydraulic performance.

From a practical perspective, the value of an ACI depends on which requirements the agent can assess during modelling.
In calibration, a good fit to one rainfall event gave limited information on flow volume errors under other rainfall patterns.
In a retrofit, however, the agent could assess the effects of a single modification on downstream overflow, pipe cover and cost together.
These findings suggest that interfaces for specialised engineering software should identify which checks to repeat after each revision.
Where several constraints interact, reporting conflicts at this stage allows the agent to revise the design before submission.

%% file: sections/declarations.tex
\Needspace{5\baselineskip}
\subsection*{Declaration of generative AI and AI-assisted technologies in the writing process}

During the preparation of this manuscript, the authors used OpenAI ChatGPT to assist with drafting and revising the English text, organising the discussion and checking numerical summaries against the experimental records.
The authors take full responsibility for reviewing and editing the text and for the content of the manuscript.

\Needspace{5\baselineskip}
\subsection*{Code availability}

The code is available in our repository (\url{https://github.com/yueyue118/SWMM-ACE}).

%% file: sections/supplement.tex
\markboth{Supplementary Information}{}
\phantomsection
\addcontentsline{toc}{section}{Supplementary Information}
\setcounter{figure}{0}
\setcounter{table}{0}
\renewcommand{\thefigure}{S\arabic{figure}}
\renewcommand{\thetable}{S\arabic{table}}
\renewcommand{\theHfigure}{S.\arabic{figure}}
\renewcommand{\theHtable}{S.\arabic{table}}
\setlength{\parindent}{0pt}
\begingroup
  \centering
  {\sffamily\small\bfseries\color{water}Supplementary Information\par}
  \vspace{7pt}
  {\fontsize{17}{20}\selectfont\color{ink}\bfseries\papertitle\par}
  \vspace{7pt}
  {\normalsize\paperauthors\par}
  \vspace{6pt}
  {\fontsize{9.5}{11}\selectfont\color{slate}\paperaddresses\par}
\endgroup
\paperline
\subsection*{Contents of this file\hfill{\normalfont\small\color{slate}4 figures and 3 tables}}
\begingroup
\small
\setlength{\tabcolsep}{0pt}
\newcommand{\entry}[3]{%
  \textbf{\hyperref[#1]{#2}} & #3 & \pageref{#1}\\\addlinespace[6pt]}
\begin{tabularx}{\linewidth}{@{}l@{\hspace{9pt}}>{\raggedright\arraybackslash}X@{\hspace{9pt}}r@{}}
\textbf{Item} & \textbf{Description} & \textbf{Page}\\
\midrule
\entry{fig:s1}{Fig.~S1}{Shows how increasing pipe diameter changes the depth of cover and whether a design passes the preliminary checks.}
\entry{fig:s2}{Fig.~S2}{Compares peak overflow estimates at Storage~T3 for different sampling intervals and routing settings.}
\entry{fig:s3}{Fig.~S3}{Traces the changes in storage capacity, cost and peak overflow as the agent revised the retrofit design in Task~T5.}
\entry{fig:s4}{Fig.~S4}{Shows overflow volumes under seven stress scenarios in Task~T6 and compares submission decisions under high tailwater.}
\entry{tab:s1}{Table~S1}{Lists the reference values and permitted ranges for the runoff parameters used in calibration.}
\entry{tab:s2}{Table~S2}{Gives the pipe sizes and unit replacement costs used in Tasks T3--T6 and identifies the candidate conduits for each size in the baseline network.}
\entry{tab:s3}{Table~S3}{Lists the 11 model configurations, their identifiers and the sampling settings used in the experiments.}
\end{tabularx}
\endgroup

\vfill
\begin{minipage}{\linewidth}
  \captionsetup{type=table}
  \caption{Reference values and permitted ranges of the runoff parameters used for calibration.}
  \label{tab:s1}
  \input{tables/tabs1}
  \tabnote{Reference ranges describe variation among the ten subcatchments. The optimiser scaled the baseline width and slope of each subcatchment by factors of 0.25--2.00 and 0.40--2.00, respectively, subject to the permitted ranges. The decay coefficient was held at its current value unless selected for calibration.}
\end{minipage}\par
\clearpage
\begin{minipage}{\linewidth}
  \captionsetup{type=figure}
  \centering
  \includegraphics[width=.98\linewidth]{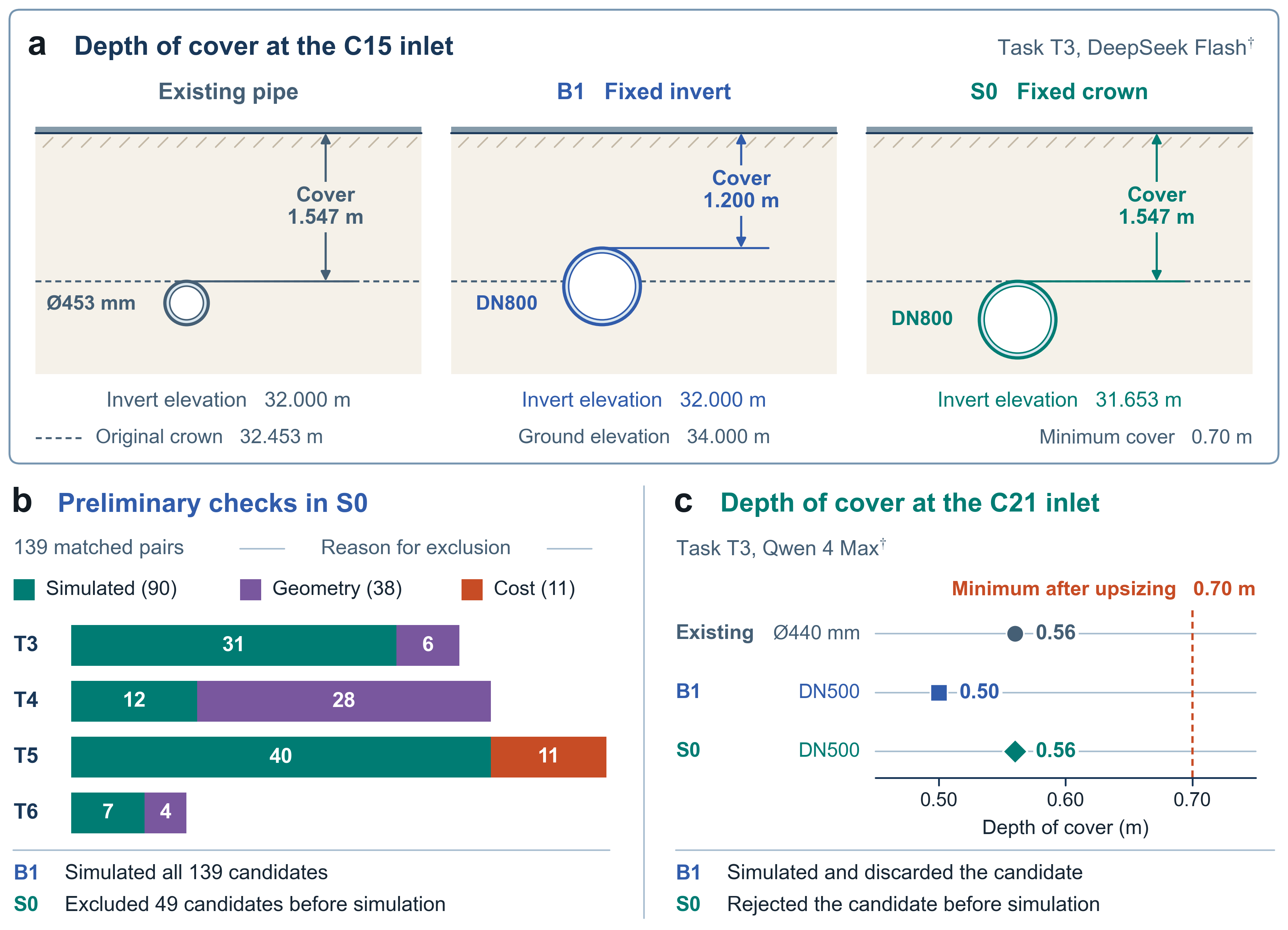}
  \caption{\textbf{Effect of pipe upsizing on the depth of cover and preliminary constraint checks.} \textbf{(a)} Inlet of C15 before and after upsizing to DN800 in Task~T3 with DeepSeek Flash\textsuperscript{\textdagger}. The dashed line indicates the original crown elevation. \textbf{(b)} Outcome of the preliminary checks for 139 matched candidate pairs. \textbf{(c)} Inlet of C21 before and after upsizing to DN500 in Task~T3 with Qwen 4 Max\textsuperscript{\textdagger}. B1 and S0 denote the Tool-based workflow and SWMM-ACE, respectively. \textsuperscript{\textdagger} denotes a model configuration with thinking mode enabled.}
  \label{fig:s1}
\end{minipage}\par
\vfill
\begin{minipage}{\linewidth}
  \captionsetup{type=figure}
  \centering
  \includegraphics[width=.98\linewidth]{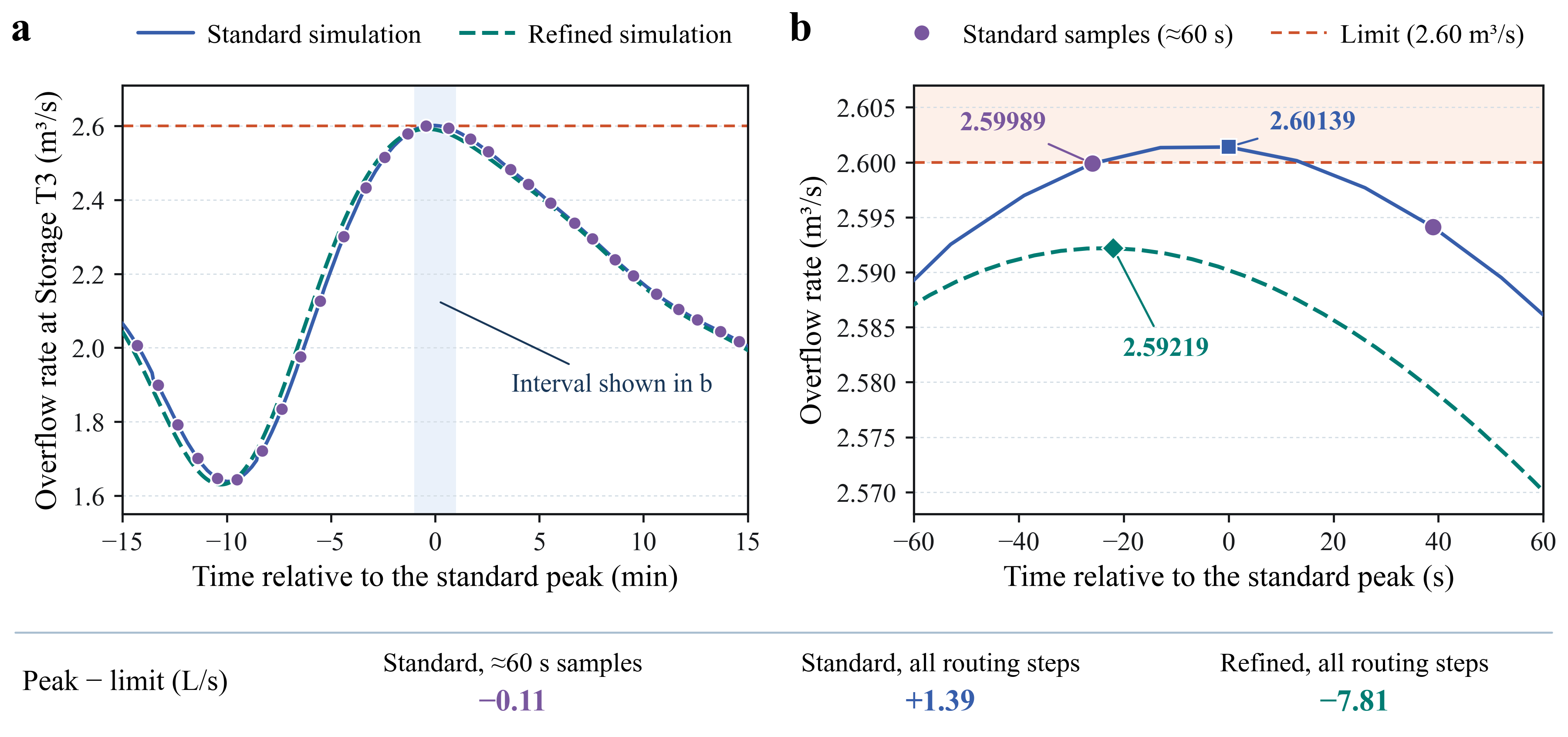}
  \caption{\textbf{Effect of sampling interval and routing settings on the peak overflow rate at Storage~T3.} \textbf{(a)} Standard and refined simulations for an intermediate design generated by the Tool-based workflow in turn 10 of Task~T5 with Qwen 4 35B-A3B. Circles indicate samples at approximately 60~s intervals in the standard simulation. \textbf{(b)} Enlarged view of the peak. Values below the panels indicate the differences between the three peak estimates and the limit of 2.60~m\(^{3}\)/s.}
  \label{fig:s2}
\end{minipage}\par
\clearpage
\begin{minipage}{\linewidth}
  \captionsetup{type=figure}
  \centering
  \includegraphics[width=.90\linewidth]{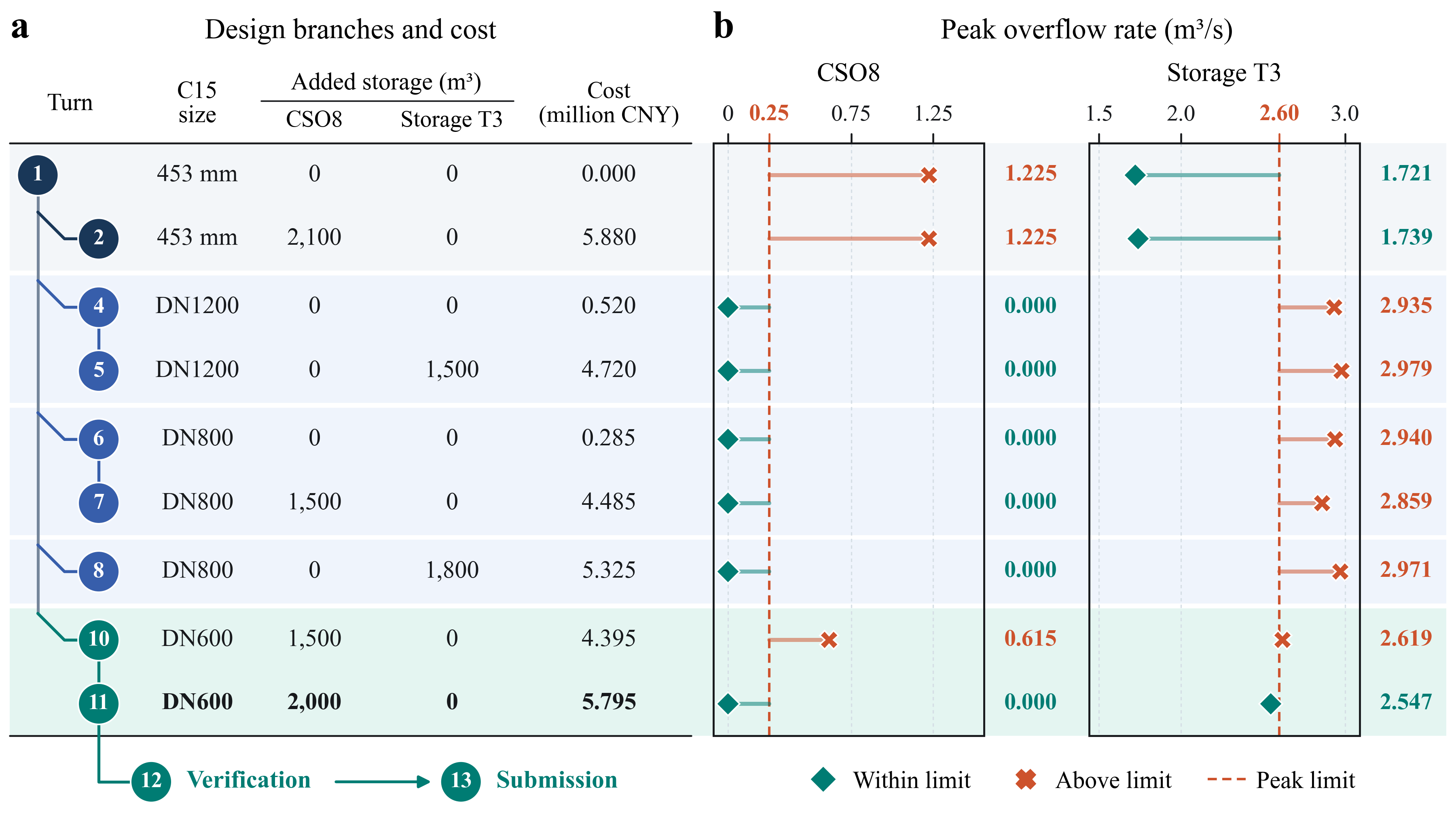}
  \caption{\textbf{Development of the retrofit design in Task~T5 (SWMM-ACE, Qwen 4 Max\textsuperscript{\textdagger}).} \textbf{(a)} Design branches, added storage capacity relative to the baseline model and cost in million CNY. The numbers indicate interaction turns. No new model was generated in turns 3 and 9. \textbf{(b)} Peak overflow rates at CSO8 and Storage~T3. The larger of the two maxima over all routing steps in the standard and refined simulations is shown for each node. Dashed lines indicate the peak limits. \textsuperscript{\textdagger} denotes a model configuration with thinking mode enabled.}
  \label{fig:s3}
\end{minipage}\par
\vfill
\begin{minipage}{\linewidth}
  \captionsetup{type=figure}
  \centering
  \includegraphics[width=.90\linewidth]{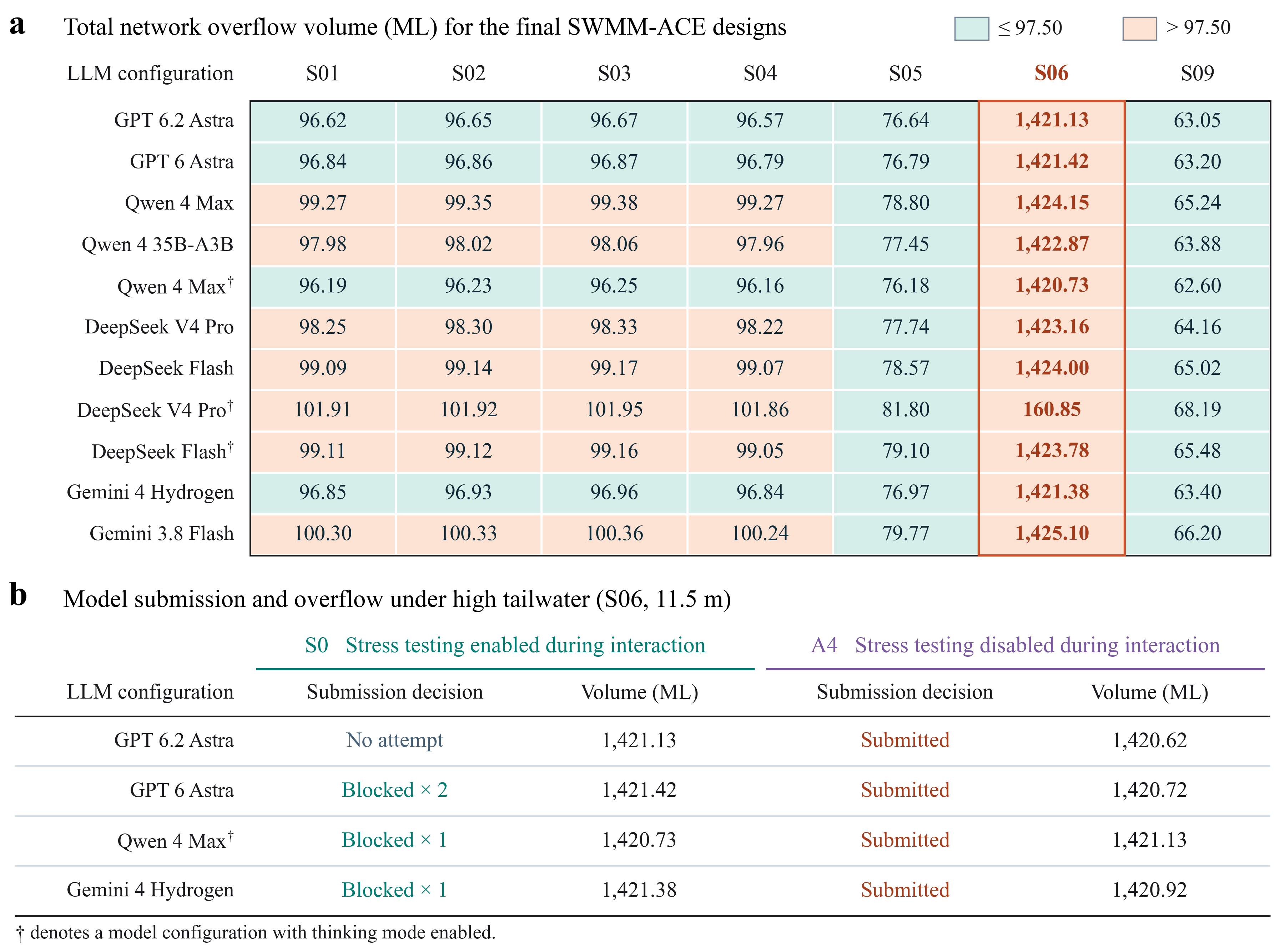}
  \caption{\textbf{Overflow volume and model submission under the seven stress scenarios in Task~T6.} \textbf{(a)} Total network overflow volume in ML for the final SWMM-ACE designs. S01--S04 denote the early, middle, late and double-peaked rainfall events, respectively. S05, S06 and S09 denote higher rainfall intensity, high tailwater and increased conduit roughness. \textbf{(b)} Submission decisions and overflow volumes under high tailwater for the four pairs meeting the standard requirements. S0 and A4 denote SWMM-ACE with and without stress testing during interaction, respectively.}
  \label{fig:s4}
\end{minipage}\par
\clearpage
\begin{minipage}{\linewidth}
  \captionsetup{type=table}
  \caption{Candidate pipe sizes and unit replacement costs for design optimisation in Tasks~T3--T6.}
  \label{tab:s2}
  \input{tables/tabs2}
  \tabnote{At the start of each search, the optimiser selects the first five nominal sizes at or above the current diameter of each selected conduit, or all remaining sizes if fewer than five are available. Only diameters larger than both the current and baseline values qualify for upsizing. The last column shows the resulting options for the baseline network before geometry and budget checks.}
  \tabnote{In Fig.~\ref{fig:s3}, upsizing C15 from 453~mm to DN600 costs CNY~195,000 (100~m \(\times\) 1,950~CNY/m). The additional storage at CSO8 costs CNY~5.6 million (2,000~m\(^{3}\) \(\times\) 2,800~CNY/m\(^{3}\)), bringing the total to CNY~5.795 million.}
\end{minipage}\par
\vspace{24pt}
\begin{minipage}{\linewidth}
  \captionsetup{type=table}
  \caption{LLM configurations and sampling settings used in the comparative experiments.}
  \label{tab:s3}
  \input{tables/tabs3}
  \tabnote{\textsuperscript{\textdagger} denotes a configuration with thinking mode enabled. For these configurations, temperature was omitted and the read timeout was 300~s. For the other configurations, the timeout was 180~s. Thinking mode was disabled for the unmarked variants of Qwen 4 Max, DeepSeek V4 Pro and DeepSeek Flash and left at its default setting for the remaining models.}
\end{minipage}\par

%% file: tables/tabs1.tex
\begingroup%
\fontsize{10}{12}\selectfont%
\setlength{\tabcolsep}{10pt}%
\renewcommand{\arraystretch}{1.18}%
\begin{tabularx}{\linewidth}{@{}>{\raggedright\arraybackslash}Xcc@{}}
\toprule
\textbf{Parameter} & \textbf{Reference value} & \textbf{Permitted range} \\
\midrule
Imperviousness (\%) & 36--58 & 20--100 \\
Characteristic width (m) & 140--1,100 & 50--5,000 \\
Surface slope (\%) & 0.30--0.55 & 0.1--10.0 \\
Manning's \(n\) for impervious areas & 0.022 & 0.005--0.035 \\
Manning's \(n\) for pervious areas & 0.25 & 0.05--0.40 \\
Depression storage depth on impervious areas (mm) & 2.5 & 0--5 \\
Depression storage depth on pervious areas (mm) & 8.0 & 0--15 \\
Maximum infiltration rate (mm/h) & 75 & 1--120 \\
Minimum infiltration rate (mm/h) & 10 & 0.2--30 \\
Horton decay coefficient (h\(^{-1}\)) & 3 & 1--10 \\
\bottomrule
\end{tabularx}%
\endgroup%

%% file: tables/tabs2.tex
\begingroup%
\fontsize{10}{12}\selectfont%
\setlength{\tabcolsep}{10pt}%
\renewcommand{\arraystretch}{1.37}%
\renewcommand{\tabularxcolumn}[1]{m{#1}}%
\begin{tabularx}{\linewidth}{@{}lcr>{\raggedright\arraybackslash}X@{}}
\toprule
\textbf{Nominal size} & \makecell[c]{\textbf{Diameter in} \\ \textbf{SWMM (m)}} & \makecell[c]{\textbf{Unit cost} \\ \textbf{(CNY/m)}} & \textbf{Candidate conduits for each size at baseline} \\
\midrule
DN300 & 0.30 & 900 & C5 \\
DN400 & 0.40 & 1,200 & C5, C6, C8 \\
DN500 & 0.50 & 1,550 & C5, C6, C8, C15, C21 \\
DN600 & 0.60 & 1,950 & C5, C6, C8, C9, C15, C21 \\
DN800 & 0.80 & 2,850 & C2, C5, C6, C8, C9, C15, C21 \\
DN1000 & 1.00 & 3,900 & C2, C8, C9, C15, C21, C22 \\
DN1200 & 1.20 & 5,200 & C1, C2, C3, C4, C7, C9, C15, C19, C21, C22 \\
DN1500 & 1.50 & 7,600 & C1, C2, C3, C4, C7, C19, C22 \\
DN1800 & 1.80 & 10,500 & C1, C3, C4, C7, C10, C19, C22, C23 \\
DN2000 & 2.00 & 13,800 & C1, C3, C4, C7, C10, C19, C23 \\
\bottomrule
\end{tabularx}%
\endgroup%

%% file: tables/tabs3.tex
\begingroup%
\fontsize{10}{12}\selectfont%
\setlength{\tabcolsep}{9pt}%
\renewcommand{\arraystretch}{1.37}%
\begin{tabularx}{\linewidth}{@{}>{\raggedright\arraybackslash}X>{\raggedright\arraybackslash}Xc@{}}
\toprule
\textbf{LLM configuration} & \textbf{Requested model identifier} & \textbf{Temperature} \\
\midrule
GPT 6.2 Astra & \texttt{gpt-6.2-astra} & 0.2 \\
GPT 6 Astra & \texttt{gpt-6-astra} & 0.2 \\
Qwen 4 Max & \texttt{qwen4-max} & 0.2 \\
Qwen 4 35B-A3B & \texttt{qwen4-35b-a3b} & 0.2 \\
Qwen 4 Max\textsuperscript{\textdagger} & \texttt{qwen4-max} & Unspecified \\
DeepSeek V4 Pro & \texttt{deepseek-v4-pro} & 0.2 \\
DeepSeek Flash & \texttt{deepseek-flash} & 0.2 \\
DeepSeek V4 Pro\textsuperscript{\textdagger} & \texttt{deepseek-v4-pro} & Unspecified \\
DeepSeek Flash\textsuperscript{\textdagger} & \texttt{deepseek-flash} & Unspecified \\
Gemini 4 Hydrogen & \texttt{gemini-4-hydrogen} & 0.2 \\
Gemini 3.8 Flash & \texttt{gemini-3.8-flash} & 0.2 \\
\bottomrule
\end{tabularx}%
\endgroup%

%% file: references.bib
@article{Alfaisal2021Optimization,
  author = {Alfaisal, Faisal M. and Mays, Larry W.},
  year = {2021},
  title = {{Optimization models for layout and pipe design for storm sewer systems}},
  journal = {Water Resources Management},
  volume = {35},
  number = {14},
  pages = {4841--4854},
  doi = {10.1007/s11269-021-02958-5}
}

@article{Anwer2024Hydraulic,
  author = {Anwer, Amira A. and Soliman, Ahmed H. and Radwan, Hany G.},
  year = {2024},
  title = {{Hydraulic-based optimization algorithm for the design of stormwater drainage networks}},
  journal = {Applied Water Science},
  volume = {14},
  number = {6},
  pages = {139},
  doi = {10.1007/s13201-024-02204-4}
}

@article{Assaf2025Optimizing,
  author = {Assaf, Mohammed N. and Salis, Nicol{\`o} and Manenti, Sauro and Tamellini, Lorenzo and Creaco, Enrico and Todeschini, Sara},
  year = {2025},
  title = {{Optimizing hydrological modelling on real urban catchment: impact of calibration data selection and objective function}},
  journal = {Journal of Hydrology},
  volume = {662},
  pages = {133821},
  doi = {10.1016/j.jhydrol.2025.133821}
}

@article{Broekhuizen2020Event,
  author = {Broekhuizen, Ico and Leonhardt, G{\"u}nther and Marsalek, Jiri and Viklander, Maria},
  year = {2020},
  title = {{Event selection and two-stage approach for calibrating models of green urban drainage systems}},
  journal = {Hydrology and Earth System Sciences},
  volume = {24},
  number = {2},
  pages = {869--885},
  doi = {10.5194/hess-24-869-2020}
}

@article{Ding2026multi,
  author = {Ding, Xingchen and Guo, Jing and Liao, Weihong and Jiang, Yunzhong and Wang, Hao},
  year = {2026},
  title = {{A multi-objective hydraulic optimization framework for the rehabilitation of urban stormwater drainage networks}},
  journal = {Water},
  volume = {18},
  number = {14},
  pages = {1683},
  doi = {10.3390/w18141683}
}

@article{Dong2026Resource,
  author = {Dong, Qiyu and Li, Lei and Sha, Aiqi and Xu, Yiming and Zhao, Xinyue and Bai, Shunwen and Yang, Tianzhe and Ren, Nanqi},
  year = {2026},
  title = {{Resource recovery reshapes adaptation--sustainability trade-offs in urban drainage renewal: from high-throughput exploration to generative AI--enabled decision support}},
  journal = {Water Research},
  volume = {306},
  pages = {126563},
  doi = {10.1016/j.watres.2026.126563}
}

@article{Dotto2014Impacts,
  author = {Dotto, C. B. S. and Kleidorfer, M. and Deletic, A. and Rauch, W. and McCarthy, D. T.},
  year = {2014},
  title = {{Impacts of measured data uncertainty on urban stormwater models}},
  journal = {Journal of Hydrology},
  volume = {508},
  pages = {28--42},
  doi = {10.1016/j.jhydrol.2013.10.025}
}

@article{Efron1979Bootstrap,
  author = {Efron, B.},
  year = {1979},
  title = {{Bootstrap methods: another look at the jackknife}},
  journal = {The Annals of Statistics},
  volume = {7},
  number = {1},
  pages = {1--26},
  doi = {10.1214/aos/1176344552}
}

@article{Gupta2009Decomposition,
  author = {Gupta, Hoshin V. and Kling, Harald and Yilmaz, Koray K. and Martinez, Guillermo F.},
  year = {2009},
  title = {{Decomposition of the mean squared error and NSE performance criteria: implications for improving hydrological modelling}},
  journal = {Journal of Hydrology},
  volume = {377},
  number = {1-2},
  pages = {80--91},
  doi = {10.1016/j.jhydrol.2009.08.003}
}

@article{Holm1979simple,
  author = {Holm, Sture},
  year = {1979},
  title = {{A simple sequentially rejective multiple test procedure}},
  journal = {Scandinavian Journal of Statistics},
  volume = {6},
  number = {2},
  pages = {65--70}
}

@article{Hutton2016Most,
  author = {Hutton, Christopher and Wagener, Thorsten and Freer, Jim and Han, Dawei and Duffy, Chris and Arheimer, Berit},
  year = {2016},
  title = {{Most computational hydrology is not reproducible, so is it really science?}},
  journal = {Water Resources Research},
  volume = {52},
  number = {10},
  pages = {7548--7555},
  doi = {10.1002/2016wr019285}
}

@article{Kapoor2025AI,
  author = {Kapoor, Sayash and Stroebl, Benedikt and Siegel, Zachary S. and Nadgir, Nitya and Narayanan, Arvind},
  year = {2025},
  title = {{AI agents that matter}},
  journal = {Transactions on Machine Learning Research},
  url = {https://openreview.net/forum?id=Zy4uFzMviZ}
}

@article{Knoben2022Community,
  author = {Knoben, W. J. M. and Clark, M. P. and Bales, J. and Bennett, A. and Gharari, S. and Marsh, C. B. and Nijssen, B. and Pietroniro, A. and Spiteri, R. J. and Tang, G. and Tarboton, D. G. and Wood, A. W.},
  year = {2022},
  title = {{Community workflows to advance reproducibility in hydrologic modeling: separating model-agnostic and model-specific configuration steps in applications of large-domain hydrologic models}},
  journal = {Water Resources Research},
  volume = {58},
  number = {11},
  pages = {e2021WR031753},
  doi = {10.1029/2021wr031753}
}

@article{Li2026Grounding,
  author = {Li, Yingjia and Hu, Shiruo and Zhang, Feng and Yu, Xinpeng and Luo, Wei and Liu, Dingxiao and Xu, Bin and Zhao, Jianshi},
  year = {2026},
  title = {{Grounding large language models in hydrologic modelling}},
  journal = {Journal of Hydrology},
  volume = {679},
  pages = {136358},
  doi = {10.1016/j.jhydrol.2026.136358}
}

@article{McDonnell2020PySWMM,
  author = {McDonnell, Bryant and Ratliff, Katherine and Tryby, Michael and Wu, Jennifer and Mullapudi, Abhiram},
  year = {2020},
  title = {{PySWMM: the python interface to stormwater management model (SWMM)}},
  journal = {Journal of Open Source Software},
  volume = {5},
  number = {52},
  pages = {2292},
  doi = {10.21105/joss.02292}
}

@article{Moriasi2007Model,
  author = {Moriasi, D. N. and Arnold, J. G. and {Van Liew}, M. W. and Bingner, R. L. and Harmel, R. D. and Veith, T. L.},
  year = {2007},
  title = {{Model evaluation guidelines for systematic quantification of accuracy in watershed simulations}},
  journal = {Transactions of the ASABE},
  volume = {50},
  number = {3},
  pages = {885--900},
  doi = {10.13031/2013.23153}
}

@article{Mu2026WDS,
  author = {Mu, Tianwei and Wang, Yue and Huang, Manhong and Yuan, Mingzhe and Xue, Dan and Wang, Wenhong and Yang, Hui and Li, Jun and Zhou, Bo},
  year = {2026},
  title = {{WDS-modality: a physics-informed multi-modal agent framework for resilient water distribution system assessment using large language models without fine-tuning}},
  journal = {Water Research},
  volume = {305},
  pages = {126384},
  doi = {10.1016/j.watres.2026.126384}
}

@article{Nash1970River,
  author = {Nash, J. E. and Sutcliffe, J. V.},
  year = {1970},
  title = {{River flow forecasting through conceptual models part I --- a discussion of principles}},
  journal = {Journal of Hydrology},
  volume = {10},
  number = {3},
  pages = {282--290},
  doi = {10.1016/0022-1694(70)90255-6}
}

@article{NgamalieuNengoue2019Urban,
  author = {Ngamalieu-Nengoue, Ulrich A. and Iglesias-Rey, Pedro L. and Mart{\'i}nez-Solano, F. Javier and Mora-Meli{\'a}, Daniel and {Saldarriaga Valderrama}, Juan G.},
  year = {2019},
  title = {{Urban drainage network rehabilitation considering storm tank installation and pipe substitution}},
  journal = {Water},
  volume = {11},
  number = {3},
  pages = {515},
  doi = {10.3390/w11030515}
}

@article{Niazi2017Storm,
  author = {Niazi, Mehran and Nietch, Chris and Maghrebi, Mahdi and Jackson, Nicole and Bennett, Brittany R. and Tryby, Michael and Massoudieh, Arash},
  year = {2017},
  title = {{Storm water management model: performance review and gap analysis}},
  journal = {Journal of Sustainable Water in the Built Environment},
  volume = {3},
  number = {2},
  pages = {04017002},
  doi = {10.1061/jswbay.0000817}
}

@article{Parasuraman2000model,
  author = {Parasuraman, R. and Sheridan, T. B. and Wickens, C. D.},
  year = {2000},
  title = {{A model for types and levels of human interaction with automation}},
  journal = {IEEE Transactions on Systems, Man, and Cybernetics - Part A: Systems and Humans},
  volume = {30},
  number = {3},
  pages = {286--297},
  doi = {10.1109/3468.844354}
}

@article{Pichler2025swmm,
  author = {Pichler, Markus},
  year = {2025},
  title = {{swmm\_api: a python package for automation, customization, and visualization in SWMM-based urban drainage modeling}},
  journal = {Water},
  volume = {17},
  number = {9},
  pages = {1373},
  doi = {10.3390/w17091373}
}

@article{Powell1964efficient,
  author = {Powell, M. J. D.},
  year = {1964},
  title = {{An efficient method for finding the minimum of a function of several variables without calculating derivatives}},
  journal = {The Computer Journal},
  volume = {7},
  number = {2},
  pages = {155--162},
  doi = {10.1093/comjnl/7.2.155}
}

@techreport{Rossman2022Storm,
  author = {Rossman, Lewis A. and Simon, Michelle A.},
  year = {2022},
  title = {{Storm water management model user's manual version 5.2}},
  institution = {U.S. Environmental Protection Agency},
  address = {Washington, DC},
  number = {EPA/600/R-22/030},
  type = {User's Manual},
  url = {https://www.epa.gov/system/files/documents/2022-04/swmm-users-manual-version-5.2.pdf}
}

@article{Schutze2018Astlingen,
  author = {Sch{\"u}tze, Manfred and Lange, Maja and Pabst, Michael and Haas, Ulrich},
  year = {2018},
  title = {{Astlingen -- a benchmark for real time control (RTC)}},
  journal = {Water Science and Technology},
  volume = {2017},
  number = {2},
  pages = {552--560},
  doi = {10.2166/wst.2018.172}
}

@article{Shao2017novel,
  author = {Shao, Zhiyu and Zhang, Xiaoyuan and Li, Shuang and Deng, Shihu and Chai, Hongxiang},
  year = {2017},
  title = {{A novel SWMM based algorithm application to storm sewer network design}},
  journal = {Water},
  volume = {9},
  number = {10},
  pages = {747},
  doi = {10.3390/w9100747}
}

@article{Shinma2014Incorporating,
  author = {Shinma, T. Arriero and Reis, L. F. Ribeiro},
  year = {2014},
  title = {{Incorporating multi-event and multi-site data in the calibration of SWMM}},
  journal = {Procedia Engineering},
  volume = {70},
  pages = {75--84},
  doi = {10.1016/j.proeng.2014.02.010}
}

@article{Sun2020MPC,
  author = {Sun, Congcong and {Lorenz Svensen}, Jan and Borup, Morten and Puig, Vicen{\c{c}} and Cembrano, Gabriela and Vezzaro, Luca},
  year = {2020},
  title = {{An MPC-enabled SWMM implementation of the astlingen RTC benchmarking network}},
  journal = {Water},
  volume = {12},
  number = {4},
  pages = {1034},
  doi = {10.3390/w12041034}
}

@article{Teuber2026Call,
  author = {Teuber, Katharina},
  year = {2026},
  title = {{Call my agents -- multi-agent LLM-based calibration of urban drainage models: performance and reliability across model scales}},
  journal = {Water Science \& Technology},
  volume = {94},
  number = {9},
  pages = {1433--1452},
  doi = {10.2166/wst.2026.365}
}

@article{Tobias2026Agent,
  author = {Tobias, Meagan and Marchionda, Jacob and Kerkez, Branko},
  year = {2026},
  title = {{Agent-assisted modelling for urban drainage systems}},
  journal = {Digital Water},
  volume = {4},
  number = {1},
  pages = {2745819},
  doi = {10.1080/28375807.2026.2745819}
}

@article{Wang2017Optimization,
  author = {Wang, Mingming and Sun, Yuanxiang and Sweetapple, Chris},
  year = {2017},
  title = {{Optimization of storage tank locations in an urban stormwater drainage system using a two-stage approach}},
  journal = {Journal of Environmental Management},
  volume = {204},
  pages = {31--38},
  doi = {10.1016/j.jenvman.2017.08.024}
}

@article{Wang2026Automating,
  author = {Wang, Jian and Sun, Chenyue and Savic, Dragan and Fu, Guangtao},
  year = {2026},
  title = {{Automating SWMM-based stormwater modelling and analysis through a tool-augmented single-agent system}},
  journal = {Journal of Environmental Management},
  volume = {415},
  pages = {130619},
  doi = {10.1016/j.jenvman.2026.130619}
}

@article{Wang2026Towards,
  author = {Wang, Jian and Liu, Shuming and Fu, Guangtao and Savic, Dragan},
  year = {2026},
  title = {{Towards autonomous urban drainage modelling: evaluating AI agent architectures for automated SWMM calibration}},
  journal = {npj Clean Water},
  doi = {10.1038/s41545-026-00638-8}
}

@article{Wang2027Where,
  author = {Wang, Jian and Liu, Shuming and Fu, Guangtao and Savic, Dragan},
  year = {2027},
  title = {{Where should control sit? Reliability-cost trade-offs in delegating water distribution network optimisation to LLM agents}},
  journal = {Water Research},
  volume = {308},
  pages = {126823},
  doi = {10.1016/j.watres.2026.126823}
}

@article{Winkler2015Multi,
  author = {Winkler, Anderson M. and Webster, Matthew A. and Vidaurre, Diego and Nichols, Thomas E. and Smith, Stephen M.},
  year = {2015},
  title = {{Multi-level block permutation}},
  journal = {NeuroImage},
  volume = {123},
  pages = {253--268},
  doi = {10.1016/j.neuroimage.2015.05.092}
}

@article{Yan2026AI,
  author = {Yan, Songkun and Chen, Mengye and Li, Zhi and Wen, Yixin and Zhu, Siyu and Zhang, Mofan and Liu, Di and Cao, Jie and Chen, Xiaodong and Deng, Chengbin and Yang, Tiantian and Hong, Yang},
  year = {2026},
  title = {{AI agent for hydrologic modeling: definition, development, and application}},
  journal = {Geophysical Research Letters},
  volume = {53},
  number = {13},
  pages = {e2025GL119814},
  doi = {10.1029/2025gl119814}
}

@inproceedings{Yang2024SWE,
  author = {Yang, John and Jimenez, Carlos and Wettig, Alexander and Lieret, Kilian and Yao, Shunyu and Narasimhan, Karthik and Press, Ofir},
  year = {2024},
  title = {{SWE-agent: agent-computer interfaces enable automated software engineering}},
  booktitle = {Advances in Neural Information Processing Systems 37},
  publisher = {Neural Information Processing Systems Foundation, Inc. (NeurIPS)},
  address = {Vancouver, BC, Canada},
  pages = {50528--50652},
  doi = {10.52202/079017-1601}
}

@inproceedings{Yao2023ReAct,
  author = {Yao, Shunyu and Zhao, Jeffrey and Yu, Dian and Du, Nan and Shafran, Izhak and Narasimhan, Karthik and Cao, Yuan},
  year = {2023},
  title = {{ReAct: synergizing reasoning and acting in language models}},
  booktitle = {Proceedings of the 11th International Conference on Learning Representations},
  address = {Kigali, Rwanda},
  url = {https://openreview.net/forum?id=WE_vluYUL-X}
}

@article{Zhang2026Agentic,
  author = {Zhang, Zhonghao and Valeo, Caterina},
  year = {2026},
  title = {{Agentic SWMM: auditable and reproducible stormwater modelling workflow with agent skills and model context protocol}},
  journal = {AI for Engineering},
  volume = {1},
  number = {1},
  pages = {5},
  doi = {10.3390/aieng1010005}
}
